\def\PaperLanguage{en}
\documentclass[pdflatex,sn-mathphys-num]{sn-jnl}
\usepackage{graphicx}
\usepackage{multirow}
\usepackage{amsmath,amssymb,amsfonts}
\usepackage{amsthm}
\usepackage{mathrsfs}
\usepackage[title]{appendix}
\usepackage{xcolor}
\usepackage{textcomp}
\usepackage{booktabs,longtable,array}
\providecommand{\PaperSectionsRoot}{sections}
\providecommand{\PaperCitationsFile}{tex/citations.tex}
\providecommand{\PaperLanguage}{en}
\RequirePackage{xcolor}

\newif\ifPaperChinese
\def\PaperLanguageEnglish{en}
\def\PaperLanguageChinese{zh}

\ifx\PaperLanguage\PaperLanguageEnglish
  \PaperChinesefalse
\else\ifx\PaperLanguage\PaperLanguageChinese
  \PaperChinesetrue
\else
  \PackageError{paper-language}
    {Unsupported PaperLanguage `\PaperLanguage'}
    {Use `en' or `zh'.}
\fi\fi

\ifPaperChinese
  \RequirePackage{iftex}
  \ifXeTeX
  \else
    \PackageError{paper-language}
      {Chinese manuscript entries require XeLaTeX}
      {Compile the selected *-zh.tex entry with `latexmk -xelatex'.}
  \fi
  \RequirePackage{xeCJK}
  \setCJKsansfont[
    BoldFont={Noto Sans CJK SC Bold},
    ItalicFont={Noto Sans CJK SC},
    BoldItalicFont={Noto Sans CJK SC Bold}
  ]{Noto Sans CJK SC}
  \setCJKmonofont[
    BoldFont={Noto Sans Mono CJK SC Bold},
    ItalicFont={Noto Sans Mono CJK SC},
    BoldItalicFont={Noto Sans Mono CJK SC Bold}
  ]{Noto Sans Mono CJK SC}
\fi

\NewDocumentCommand{\BiText}{m m O{}}{%
  \ifPaperChinese
    #1%
  \else
    #2%
  \fi
}

\NewDocumentCommand{\BiHeading}{m m}{%
  #2%
}

\def\PaperCitationEmpty{}
\newif\ifPaperHasCitations
\PaperHasCitationsfalse
\NewDocumentCommand{\DeclareCitationSlot}{m m m}{%
  \ifcsname PaperCitationKeys:#1\endcsname
    \PackageError{citation-slots}
      {Duplicate citation slot `#1'}
      {Each citation slot identifier must be declared exactly once.}%
  \else
    \expandafter\gdef\csname PaperCitationKeys:#1\endcsname{#3}%
  \fi
}

\NewDocumentCommand{\CitationSlot}{m}{%
  \begingroup
  \ifcsname PaperCitationKeys:#1\endcsname
    \edef\PaperCitationKeys{\csname PaperCitationKeys:#1\endcsname}%
    \ifx\PaperCitationKeys\PaperCitationEmpty
      \PackageWarning{citation-slots}{Citation slot `#1' is pending}%
      \textsuperscript{\textcolor{red!70!black}{[\textsc{cite}:\texttt{#1}]}}%
    \else
      \global\PaperHasCitationstrue
      \expandafter\cite\expandafter{\PaperCitationKeys}%
    \fi
  \else
    \PackageError{citation-slots}
      {Unknown citation slot `#1'}
      {Declare this identifier in \PaperCitationsFile.}%
    \textsuperscript{\textcolor{red!70!black}{[\textsc{cite}:unknown]}}%
  \fi
  \endgroup
}

\DeclareCitationSlot
  {intro-optical-surface-measurement}
  {}
  {geng2011structuredlight}

\DeclareCitationSlot
  {intro-diamond-adoption}
  {}
  {luo2026diamondpmp,qiu2024dlp4500phaseerror}

\DeclareCitationSlot
  {intro-diamond-side-illumination}
  {}
  {ti2022dlp4500datasheet,ti2015dlp03chipset}

\DeclareCitationSlot
  {intro-diamond-optical-packaging}
  {}
  {farris2019headlamps}

\DeclareCitationSlot
  {intro-diamond-directional-sampling}
  {}
  {farris2019headlamps}

\DeclareCitationSlot
  {intro-phase-recovery-foundations}
  {}
  {zuo2018pspreview,zhang2018absolutephase}

\DeclareCitationSlot
  {intro-fpp-background-and-principle}
  {}
  {xu2020fppstatus}

\DeclareCitationSlot
  {intro-phase-coordinate-triangulation}
  {}
  {lv2023precision}

\DeclareCitationSlot
  {intro-remapping-imaging-model}
  {}
  {luo2026diamondpmp}

\DeclareCitationSlot
  {intro-discrete-fringe-imaging}
  {}
  {hyun2020pixelshape,luo2026diamondpmp}

\DeclareCitationSlot
  {intro-intensity-phase-depth-variance}
  {}
  {lv2023precision}

\DeclareCitationSlot
  {intro-fringe-direction-precision}
  {}
  {lv2026unified}

\DeclareCitationSlot
  {intro-surface-geometry-applications}
  {}
  {geng2011structuredlight,wu2026fppreview}

\DeclareCitationSlot
  {intro-optical-3d-noncontact}
  {}
  {geng2011structuredlight,zuo2018pspreview}

\DeclareCitationSlot
  {intro-optical-metrology-applications}
  {}
  {geng2011structuredlight,zuo2018pspreview,wu2026fppreview}

\DeclareCitationSlot
  {intro-optical-3d-method-families}
  {}
  {geng2011structuredlight,lv2023precision,lv2026unified}

\DeclareCitationSlot
  {intro-structured-light-correspondence}
  {}
  {geng2011structuredlight,zhang2006calibration}

\DeclareCitationSlot
  {intro-fpp-principle-and-triangulation}
  {}
  {xu2020fppstatus,lv2022opte3}

\DeclareCitationSlot
  {intro-fpp-industrial-metrology}
  {}
  {xu2020fppstatus,wu2026fppreview}

\DeclareCitationSlot
  {intro-early-phase-geometry-calibration}
  {}
  {chen2005dfpcalibration,zhang2006calibration,lv2022opte3}

\DeclareCitationSlot
  {intro-continuous-phase-subpixel-coordinate}
  {}
  {geng2011structuredlight,juarez2023spatialpoint,lv2023precision}

\DeclareCitationSlot
  {intro-typical-fpp-system}
  {}
  {geng2011structuredlight,xu2020fppstatus}

\DeclareCitationSlot
  {intro-phase-shifted-fringe-acquisition}
  {}
  {zuo2018pspreview,zhang2006calibration}

\DeclareCitationSlot
  {intro-absolute-phase-recovery}
  {}
  {zhang2018absolutephase,zuo2016temporalunwrapping}

\DeclareCitationSlot
  {intro-phase-to-projector-coordinate}
  {}
  {lv2022opte3,zhang2006calibration}

\DeclareCitationSlot
  {intro-camera-projector-triangulation}
  {}
  {zhang2006calibration,lv2022opte3}

\DeclareCitationSlot
  {intro-ideal-phase-coordinate-model}
  {}
  {lv2022opte3,zuo2018pspreview}

\DeclareCitationSlot
  {intro-discrete-slm-support}
  {}
  {hyun2020pixelshape,cheng2024remapping}

\DeclareCitationSlot
  {intro-slm-structure-effects}
  {}
  {hyun2020pixelshape,zhang2023arrangement,cheng2024remapping}

\DeclareCitationSlot
  {intro-layout-mitigation-methods}
  {}
  {zhang2023arrangement,cheng2024remapping}

\DeclareCitationSlot
  {intro-related-work-scope-gap}
  {}
  {hyun2020pixelshape,zhang2023arrangement,cheng2024remapping,guo2025depixelating}

\DeclareCitationSlot
  {intro-systematic-phase-bias-propagation}
  {}
  {you2022offset,zhao2022illumination}

\DeclareCitationSlot
  {intro-calibration-phase-error-propagation}
  {}
  {zhao2022illumination}

\DeclareCitationSlot
  {intro-deterministic-offset-propagation}
  {}
  {you2022offset}

\DeclareCitationSlot
  {intro-projection-instability-compensation}
  {}
  {qiu2024dlp4500phaseerror}

\DeclareCitationSlot
  {intro-precision-and-systematic-errors}
  {}
  {lv2023precision,lv2026unified,you2022offset,zhao2022illumination}

\DeclareCitationSlot
  {intro-dmd-coordinate-model}
  {}
  {chen2005dfpcalibration}

\DeclareCitationSlot
  {intro-diamond-coordinate-calibration}
  {}
  {wilm2014dlpcalibration}

\DeclareCitationSlot
  {intro-dmd-coordinate-and-layout-calibration}
  {}
  {chen2005dfpcalibration,wilm2014dlpcalibration}

\DeclareCitationSlot
  {results-parameter-fringe-rationale}
  {}
  {lv2022opte3,lv2023precision}

\DeclareCitationSlot
  {results-parameter-blur-rationale}
  {}
  {lv2023precision}

\DeclareCitationSlot
  {results-parameter-footprint-rationale}
  {}
  {hyun2020pixelshape}

\DeclareCitationSlot
  {results-parameter-depth-rationale}
  {}
  {lv2023precision}

\DeclareCitationSlot
  {results-single-coordinate-triangulation}
  {}
  {zhang2006calibration,lv2022opte3}

\DeclareCitationSlot
  {results-optimal-fringe-epipolar-orientation}
  {}
  {lv2022opte3,wang2013optimalangle}

\DeclareCitationSlot
  {results-epipolar-phase-line-intersection}
  {}
  {lv2022opte3}

\DeclareCitationSlot
  {results-dual-phase-coordinate-recovery}
  {}
  {lv2022opte3}

\DeclareCitationSlot
  {results-finite-slm-support-model}
  {}
  {hyun2020pixelshape,luo2026diamondpmp}

\DeclareCitationSlot
  {results-optical-psf-spatial-mixing}
  {}
  {cheng2024remapping,hyun2020pixelshape}

\DeclareCitationSlot
  {results-system-psf-gaussian-model}
  {}
  {zuo2018pspreview,zhang2023arrangement}

\DeclareCitationSlot
  {methods-spatial-intensity-mixing}
  {}
  {hu2023discontinuities}

\DeclareCitationSlot
  {methods-four-step-quadrature}
  {}
  {fischer2017evaluation}

\DeclareCitationSlot
  {results-phase-shifting-intensity-model}
  {}
  {zuo2018pspreview,hyun2020pixelshape}

\DeclareCitationSlot
  {results-complex-phase-shift-demodulation}
  {}
  {zuo2018pspreview}

\DeclareCitationSlot
  {results-cascaded-optical-convolution}
  {}
  {luo2026diamondpmp}

\DeclareCitationSlot
  {results-gaussian-convolution-variance}
  {}
  {lindeberg1994scalespace}

\DeclareCitationSlot
  {results-projector-raster-input-grid}
  {}
  {ti2018dlpc350programmer,hyun2020pixelshape}

\DeclareCitationSlot
  {results-standard-sinusoidal-fringe-model}
  {}
  {zuo2018pspreview,lv2022opte3}

\DeclareCitationSlot
  {results-dlp4500-diamond-layout}
  {}
  {ti2022dlp4500datasheet,ti2015lightcrafter4500}

\DeclareCitationSlot
  {results-phase-error-propagation-framework}
  {}
  {lv2022opte3,lv2023precision}

\DeclareCitationSlot
  {experiments-camera-projector-calibration}
  {}
  {zhang2006calibration,feng2021calibration}

\DeclareCitationSlot
  {experiments-relative-pose-error-metrics}
  {}
  {huynh2009rotationmetrics}

\DeclareCitationSlot
  {experiments-epipolar-point-line-distance}
  {}
  {hartley1997triangulation}

\DeclareCitationSlot
  {experiments-gauge-lmeds}
  {}
  {rousseeuw1984leastmedian}

\DeclareCitationSlot
  {experiments-gauge-tukey-irls}
  {}
  {holland1977robust}

\DeclareCitationSlot
  {experiments-gauge-modified-z}
  {}
  {iglewicz1993outliers}

\DeclareCitationSlot
  {experiments-iso-10360-13-geometric-characteristics}
  {}
  {iso10360_13_2021}

\DeclareCitationSlot
  {experiments-blender-simulation-platform}
  {}
  {jia2026dmdsimulator}

\DeclareCitationSlot
  {methods-graycode-fourstep-phase-shifting}
  {}
  {zuo2018pspreview,zhang2018absolutephase,zuo2016temporalunwrapping}

\DeclareCitationSlot
  {supp-complementary-gray-fringe-order}
  {}
  {zhang2012complementarygray}

\DeclareCitationSlot
  {intro-coordinate-accuracy-factors}
  {}
  {juarez2023spatialpoint,lv2023precision,feng2021calibration}

\DeclareCitationSlot
  {intro-measurement-chain}
  {}
  {zhang2018absolutephase,lv2022opte3}

\DeclareCitationSlot
  {intro-calibration-correspondence}
  {}
  {zhang2006calibration,feng2021calibration}

\DeclareCitationSlot
  {intro-error-control-review}
  {}
  {zuo2018pspreview,zhang2018absolutephase,feng2021calibration}

\DeclareCitationSlot
  {intro-calibration-model-families}
  {}
  {feng2021calibration}

\DeclareCitationSlot
  {intro-precision-models}
  {}
  {lv2023precision,lv2026unified}

\DeclareCitationSlot
  {intro-dlp-arrangements}
  {}
  {hyun2020pixelshape,cheng2024remapping}

\DeclareCitationSlot
  {intro-dlp-logical-physical-mapping}
  {}
  {ti2022dlp4500datasheet,wilm2014dlpcalibration,farris2019headlamps}

\DeclareCitationSlot
  {intro-pixel-shape-study}
  {}
  {hyun2020pixelshape}

\DeclareCitationSlot
  {intro-arrangement-defocus-study}
  {}
  {zhang2023arrangement}

\DeclareCitationSlot
  {intro-remapping-study}
  {}
  {luo2026diamondpmp}

\DeclareCitationSlot
  {methods-pseudopixel-remapping-design-basis}
  {}
  {wilm2014dlpcalibration}

\DeclareCitationSlot
  {methods-remapping-design-inspiration}
  {}
  {zhang2023arrangement,cheng2024remapping}

\DeclareCitationSlot
  {intro-depixelating-study}
  {}
  {guo2025depixelating}

\DeclareCitationSlot
  {intro-inverse-camera-geometry}
  {}
  {martynov2011inversecamera}

\DeclareCitationSlot
  {intro-digital-fringe-projection}
  {}
  {geng2011structuredlight,zuo2018pspreview}

\DeclareCitationSlot
  {intro-fringe-pattern-loading}
  {}
  {wilm2014dlpcalibration,ti2022dlp4500datasheet}

\DeclareCitationSlot
  {intro-dlp-structured-light}
  {}
  {ti2022dlp4500datasheet}

\DeclareCitationSlot
  {discussion-position-and-imaging-foundations}
  {}
  {wilm2014dlpcalibration,luo2026diamondpmp}

\newcounter{SupplementarySectionIndex}
\newcounter{SupplementarySubsectionIndex}
\newcommand{\SupplementarySectionEntry}[2]{%
  \stepcounter{SupplementarySectionIndex}%
  \setcounter{SupplementarySubsectionIndex}{0}%
  \ifcsname SupplementarySectionNumber:#1\endcsname
    \PackageError{supplementary-sections}{Duplicate section key `#1'}
      {Keep each section key unique in the supplementary input wrapper.}%
  \fi
  \expandafter\edef\csname SupplementarySectionNumber:#1\endcsname
    {S\arabic{SupplementarySectionIndex}}%
}
\newcommand{\SupplementarySubsectionEntry}[1]{%
  \stepcounter{SupplementarySubsectionIndex}%
  \ifcsname SupplementarySectionNumber:#1\endcsname
    \PackageError{supplementary-sections}{Duplicate subsection key `#1'}
      {Keep each subsection key unique in the supplementary input wrapper.}%
  \fi
  \expandafter\edef\csname SupplementarySectionNumber:#1\endcsname
    {S\arabic{SupplementarySectionIndex}.\arabic{SupplementarySubsectionIndex}}%
}
\newcommand{\SupplementarySectionAlias}[2]{%
  \ifcsname SupplementarySectionNumber:#1\endcsname
    \PackageError{supplementary-sections}{Duplicate alias key `#1'}
      {Keep each semantic key unique.}%
  \fi
  \ifcsname SupplementarySectionNumber:#2\endcsname
    \expandafter\edef\csname SupplementarySectionNumber:#1\endcsname
      {\csname SupplementarySectionNumber:#2\endcsname}%
  \else
    \PackageError{supplementary-sections}{Unknown alias target `#2'}
      {Declare the target before its alias.}%
  \fi
}
\newcounter{SupplementaryTableIndex}
\newcommand{\SupplementaryTablesEntry}[1]{}
\newcommand{\SupplementaryTableEntry}[1]{%
  \stepcounter{SupplementaryTableIndex}%
  \ifcsname SupplementaryTableNumber:#1\endcsname
    \PackageError{supplementary-tables}{Duplicate table key `#1'}{Keep each table key unique.}%
  \fi
  \expandafter\edef\csname SupplementaryTableNumber:#1\endcsname
    {S\arabic{SupplementaryTableIndex}}%
}
\DeclareRobustCommand{\SupplementaryTableRef}[1]{%
  \ifcsname SupplementaryTableNumber:#1\endcsname
    \csname SupplementaryTableNumber:#1\endcsname
  \else
    \PackageError{supplementary-tables}{Unknown table key `#1'}{Declare the table in the supplementary wrapper.}%
  \fi
}
\SupplementarySectionEntry{suppsec:optical-mixing-phase-residuals}{\PaperSectionsRoot/05-supplementary/01-optical-mixing}

\SupplementarySectionEntry{suppsec:digital-phase-reference}{\PaperSectionsRoot/05-supplementary/03-decoding-and-localization}

\SupplementarySectionEntry{suppsec:within-cell-localization-error}{\PaperSectionsRoot/05-supplementary/04-localization-comparison}
\DeclareRobustCommand{\SupplementarySectionRef}[1]{%
  \ifcsname SupplementarySectionNumber:#1\endcsname
    \csname SupplementarySectionNumber:#1\endcsname
  \else
    \PackageError{supplementary-sections}{Unknown section key `#1'}
      {Use a key declared in the supplementary input wrapper.}%
  \fi
}
\newcommand{\PaperTitleEnglish}{%
  Micromirror-aware phase matching for projector-induced error correction in high-precision fringe projection profilometry
}

\newcommand{\PaperAbstract}{%
\BiText
  {}
  {Fringe projection profilometry (FPP) is a dominant technique for non-contact, fast, and high-precision three-dimensional (3D) measurement, in which subpixel stereo matching between the phase distributions on the image planes of the projector and the camera is a key factor governing the achievable measurement precision. For physical fringe generation in FPP systems, digital projectors have become the mainstream device owing to their flexible encoding and high-speed switching capabilities.}
\BiText
  {}
  {However, practical digital projectors cannot perfectly reproduce the designed fringe patterns owing to their local structural features, causing a mismatch between the phase distributions on the projector image plane in the physical system and those assumed in the algorithmic model, and thus introducing often-overlooked 3D measurement errors.}
\BiText
  {}
  {In this paper, we establish an error propagation model linking the deviation between the designed and physically generated fringes on the projector image plane to the final depth data.}
\BiText
  {}
  {}
\BiText
  {}
  {Guided by this model, we then introduce two complementary strategies to reduce depth bias: designing fringe patterns based on the spatial arrangement of the micromirrors, and performing model-informed phase matching by mapping measured phases to projector coordinates via four-neighbor interpolation along the lines between adjacent micromirror centers.}
\BiText
  {}
  {Systematic simulations validate the proposed error propagation model, and physical experiments further demonstrate that the two strategies together yield more precise reconstructions than conventional FPP, confirming the effectiveness of both the model and the proposed methods.}
}

\theoremstyle{thmstyleone}

\theoremstyle{thmstyletwo}

\theoremstyle{thmstylethree}

\begin{document}
\title[\PaperTitleEnglish]{\PaperTitleEnglish}
\author[1]{\fnm{Zhizhou} \sur{Jia}}\email{jiazhizhou@bit.edu.cn}

\author[1]{\fnm{Yu} \sur{Zhang}}\email{yuzhang@bit.edu.cn}

\author[1]{\fnm{Mengyang} \sur{Ma}}\email{mamengyang@bit.edu.cn}

\author[1]{\fnm{Yuetao} \sur{Li}}\email{liyuetaochn@bit.edu.cn}

\author[2]{\fnm{Shenzhen} \sur{Lv}}\email{shenzhen.lyu@ntu.edu.sg}

\author[1,3]{\fnm{Qun} \sur{Hao}}\email{qhao@bit.edu.cn}

\author*[1]{\fnm{Shaohui} \sur{Zhang}}\email{zhangshaohui@bit.edu.cn}

\affil*[1]{\orgdiv{School of Optics and Photonics}, \orgname{Beijing Institute of Technology}, \orgaddress{\city{Beijing}, \postcode{100081}, \country{China}}}

\affil[2]{\orgname{Nanyang Technological University}, \orgaddress{\country{Singapore}}}

\affil[3]{\orgdiv{School of Optoelectronic Engineering}, \orgname{Changchun University of Science and Technology}, \orgaddress{\city{Changchun}, \postcode{130022}, \country{China}}}
\abstract{\PaperAbstract}
\maketitle

\section{%
\BiHeading
  {}
  {Introduction}
}\label{sec:introduction}

\BiText
  {}
  {Fringe projection profilometry (FPP) is a non-contact optical technique for high-speed, high-precision measurement of three-dimensional surface shape \CitationSlot{intro-optical-surface-measurement} \CitationSlot{intro-fpp-background-and-principle}.}%
\ifPaperChinese\par\else\space\fi%
\BiText
  {}
  {In phase-shifting FPP, the absolute fringe phase is recovered from the intensity sequence recorded at each camera pixel \CitationSlot{intro-phase-recovery-foundations}.}
\BiText
  {}
  {This phase is then converted to a projector coordinate with subpixel precision \CitationSlot{intro-phase-to-projector-coordinate} using the known phase distribution of the designed pattern \CitationSlot{intro-ideal-phase-coordinate-model}.}
\BiText
  {}
  {Triangulation combines this correspondence with the calibrated camera–projector geometry to recover the three-dimensional position of the surface point \CitationSlot{intro-structured-light-correspondence} \CitationSlot{intro-phase-coordinate-triangulation}.}

\BiText
  {}
  {In many FPP projectors, a digital micromirror device (DMD) displays phase-shifted fringe patterns in rapid succession \CitationSlot{intro-digital-fringe-projection} \CitationSlot{intro-dlp-structured-light}.}
\BiText
  {}
  {When patterns of a chosen period and orientation are defined on the input pixel grid, each micromirror projects an intensity sequence that encodes the phase assigned to the corresponding input pixel \CitationSlot{intro-fringe-pattern-loading}.}

\BiText
  {}
  {However, the input pixels and the micromirror centres may be arranged differently.}
\BiText
  {}
  {If an input pixel and its corresponding micromirror centre lie at different positions along the fringe phase gradient, the designed and projected patterns have different phase distributions.}
\BiText
  {}
  {Even when the phase is recovered accurately, decoding it with the designed phase distribution can shift the estimated projector coordinate.}
\BiText
  {}
  {This coordinate shift changes the direction of the projector ray used in triangulation and can therefore bias the reconstructed depth.}
\BiText
  {}
  {}

\BiText
  {}
  {Previous studies have examined how the shape and arrangement of projector pixels affect reconstruction quality in FPP.}
\BiText
  {}
  {Hyun and Zhang found that when a single projected pixel spanned several pixels in the camera image, rectangular projector pixels produced smaller phase errors than diamond-shaped pixels \CitationSlot{intro-pixel-shape-study}.}
\BiText
  {}
  {For diamond DMDs, Wilm et al. used the row and column positions of the micromirror centres as projector coordinates for phase encoding, calibration and reconstruction \CitationSlot{intro-diamond-coordinate-calibration}. Luo et al. remapped the fringe patterns to match the staggered micromirror array, doubling the spatial sampling frequency for vertical fringes \CitationSlot{intro-remapping-study}.}
\BiText
  {}
  {They also used a neural network to smooth the captured fringe images before phase recovery \CitationSlot{intro-remapping-study}. Guo et al. placed a binary phase mask near the projector lens to reduce pixelation in the projected fringes \CitationSlot{intro-depixelating-study}.}
\BiText
  {}
  {These studies show how to account for micromirror positions in calibration, improve fringe sampling and reduce pixel-related phase errors. A model is still needed to predict the bias in triangulated depth when the input pixel used for phase assignment is offset from the corresponding micromirror centre.}

\BiText
  {}
  {Precision models for FPP predict the variance in reconstructed depth due to measurement noise.}
\BiText
  {}
  {Lv and Qian derived the phase variance from noise in the recorded fringe intensities and propagated it through triangulation to obtain the depth variance \CitationSlot{intro-intensity-phase-depth-variance}.}
\BiText
  {}
  {Lv et al. showed that the camera–projector geometry determines which fringe orientation yields the lowest depth variance \CitationSlot{intro-fringe-direction-precision}.}
\BiText
  {}
  {The recovered phase can exhibit systematic errors as well as random fluctuations. You et al. showed that Floyd–Steinberg binarisation can shift the fringes and introduce a fixed phase error \CitationSlot{intro-deterministic-offset-propagation}, while Qiu et al. linked phase errors to unstable projection when the pattern data exceeded the DLP4500’s buffer capacity \CitationSlot{intro-projection-instability-compensation}.}
\BiText
  {}
  {Together, these studies link intensity noise to depth variance and identify specific sources of systematic phase error.}
\BiText
  {}
  {However, they do not quantify how fringe pattern geometry and imaging conditions affect the depth bias caused by the mismatch between the input pixel grid and the micromirror array, a relationship which is important for developing a comprehensive FPP error model.}

\BiText
  {}
  {We therefore develop an error-propagation model to quantify the depth bias caused by this mismatch.}
\BiText
  {}
  {For each set of imaging conditions, the model predicts the change in triangulated depth that results when the designed and projected patterns have different phase distributions.}
\BiText
  {}
  {Guided by the model, we introduce two complementary methods for fringe design and decoding. The first assigns fringe phase at the micromirror centres. The second recovers projector coordinates from the measured phases using four-neighbour interpolation along the lines between adjacent centres in the micromirror array.}
\BiText
  {}
  {Plane simulations validated the model’s prediction of the depth bias caused by a mismatch in phase-assignment position. In physical experiments, the two methods together yielded more precise surface reconstructions than conventional FPP.}
\ifPaperChinese\else\clearpage\fi
\section{%
\BiHeading
  {}
  {Results}
}\label{sec:results}

\providecommand{\PaperFigureDraftMode}{1}
\providecommand{\DraftFigureBox}[2]{%
  \begingroup
  \setlength{\fboxsep}{0pt}%
  \setlength{\fboxrule}{0.6pt}%
  \noindent\fbox{%
    \parbox[c][#1][c]{\dimexpr\linewidth-2\fboxrule\relax}{%
      \centering\small\color{gray}#2\par}}%
  \endgroup
}
\providecommand{\DraftFigureCallout}[1]{%
  \ifnum\PaperFigureDraftMode=1\relax
    \par\noindent{\small\color{blue}#1}\par
  \fi
}

\subsection{%
\BiHeading
  {}
  {Coordinate bias from positional mismatch and its propagation into depth error}
}\label{subsec:phase-position-consistency}\label{subsec:arrangement-induced-phase-coordinate-bias}

\begin{figure}[htbp]
\centering
\includegraphics[width=\textwidth]{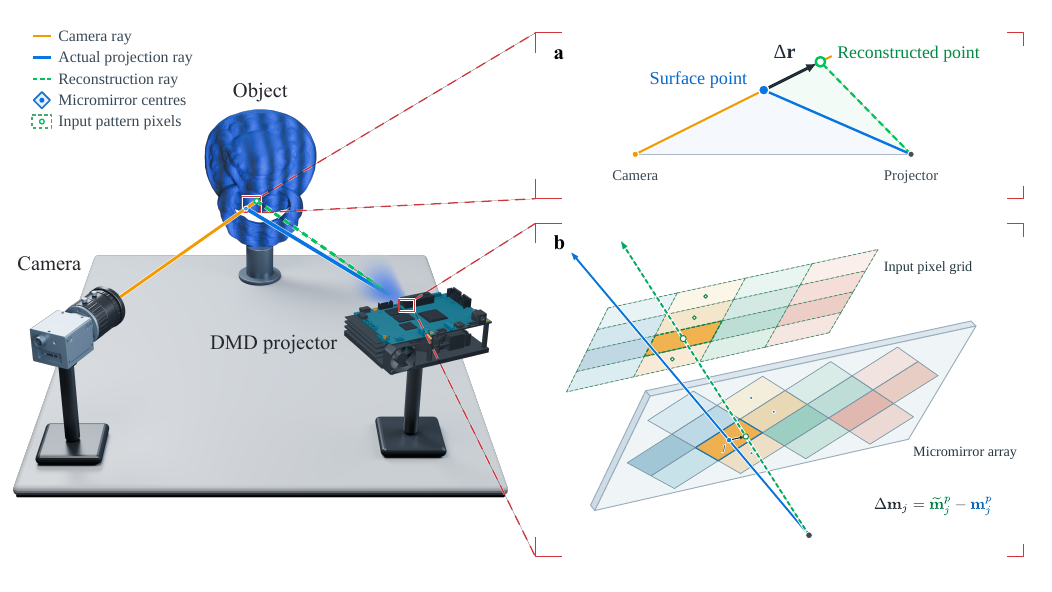}
\caption{%
\BiText
  {}
  {Effect of the offset between input pixel positions and micromirror centres on triangulation.}
\BiText
  {}
  {\textbf{a} Under ideal centre sampling, the actual projection ray (solid blue) intersects the camera ray at the surface point. Using the reconstruction ray (dashed green) shifts this intersection by $\Delta\mathbf{r}$ (black arrow).}
\BiText
  {}
  {\textbf{b} In the exploded view, matching colours identify a micromirror and its corresponding input pixel. The black arrow shows the in-plane offset $\Delta\mathbf m_j=\widetilde{\mathbf m}_j^p-\mathbf m_j^p$ from the micromirror centre (filled blue dot) to the input pixel position (open green circle). The displacements and the angle between the projector rays are exaggerated for clarity.}
}\label{fig:section-2-1-problem-overview}
\end{figure}

\BiText
  {}
  {The fringe patterns are defined on the input pixel grid, and each micromirror encodes the phase assigned to its corresponding input pixel.}
\BiText
  {}
  {If the pixel and the mirror centre lie at different positions along the fringe phase gradient, the designed and projected phase distributions differ (Fig.~\ref{fig:section-2-1-problem-overview}b).}
\BiText
  {}
  {At each camera pixel, we recover the absolute phase of the projected fringes from the recorded intensity sequence.}
\BiText
  {}
  {Then we use the designed phase distribution to convert this phase to a projector coordinate. When the same phase value occurs at different positions in the designed and projected patterns, this conversion yields a shifted coordinate even if the phase is recovered exactly. The resulting shift can change the direction of the projector ray and bias the depth obtained by triangulation (Fig.~\ref{fig:section-2-1-problem-overview}a).}

\BiText
  {}
  {For fringe direction $k$, let $\Delta s_{j,k}$ denote the signed component of the displacement $\Delta\mathbf m_j$ along the fringe phase gradient (Fig.~\ref{fig:section-2-1-problem-overview}b). For a linear fringe pattern of period $T_k$, the phase offset encoded by mirror $j$ is $\Delta\phi_{j,k}=(2\pi/T_k)\,\Delta s_{j,k}$ \CitationSlot{results-parameter-fringe-rationale}. To predict the phase at a camera pixel, we sum the intensity contributions from individual micromirrors at each phase step and demodulate the resulting sequence. Optical blur can alter the observed phase shift $\delta\phi_k$ by changing the relative contributions of micromirrors with different encoded phase offsets (Section~\ref{subsec:optical-mixing-propagation} and Supplementary Section~\SupplementarySectionRef{suppsec:optical-mixing-phase-residuals}).}

\BiText
  {}
  {We generate both sets of sinusoidal fringe patterns from the same design phase distribution. Under \emph{input pixel assignment}, each micromirror encodes the phase at the corresponding input pixel. Under \emph{micromirror-centre assignment}, each micromirror encodes the phase at its own physical centre. With the imaging conditions held fixed, the mismatch-induced depth bias $\Delta Z_{\mathrm{mis}}$ is the depth reconstructed under input pixel assignment minus the depth reconstructed under micromirror-centre assignment. For two fringe directions with linearly independent phase gradients, the observed phase shifts form the vector $\delta\boldsymbol\phi=(\delta\phi_1,\delta\phi_2)^{\mathsf T}$. The inverse phase-gradient matrix $\mathbf G_{\mathrm{ideal}}^{-1}$ converts this vector to a shift in projector coordinates. A first-order approximation of the triangulation function then gives the resulting depth bias $\Delta Z_{\mathrm{mis}}$.}
\begin{equation}
\Delta Z_{\mathrm{mis}}
\simeq
\left[\mathbf J_{\mathcal T,m}\,
      \mathbf G_{\mathrm{ideal}}^{-1}\delta\boldsymbol\phi\right]_Z .
\label{eq:general-assignment-depth-propagation}
\end{equation}

\BiText
  {}
  {}

\BiText
  {}
  {Here the triangulation Jacobian $\mathbf J_{\mathcal T,m}$ maps the projector coordinate shift to a three-dimensional displacement, and $[\cdot]_Z$ selects its depth component (Section~\ref{subsubsec:focal-geometry-effects}). In the baseline simulation, this first-order prediction agreed with the mismatch-induced depth bias obtained from the Blender reconstructions. We retained floating-point intensities in both the projected fringe patterns and the rendered camera images (Section~\ref{subsec:simulation-experiments}).}

\begin{figure}[!htbp]
\centering
\includegraphics[width=\textwidth]{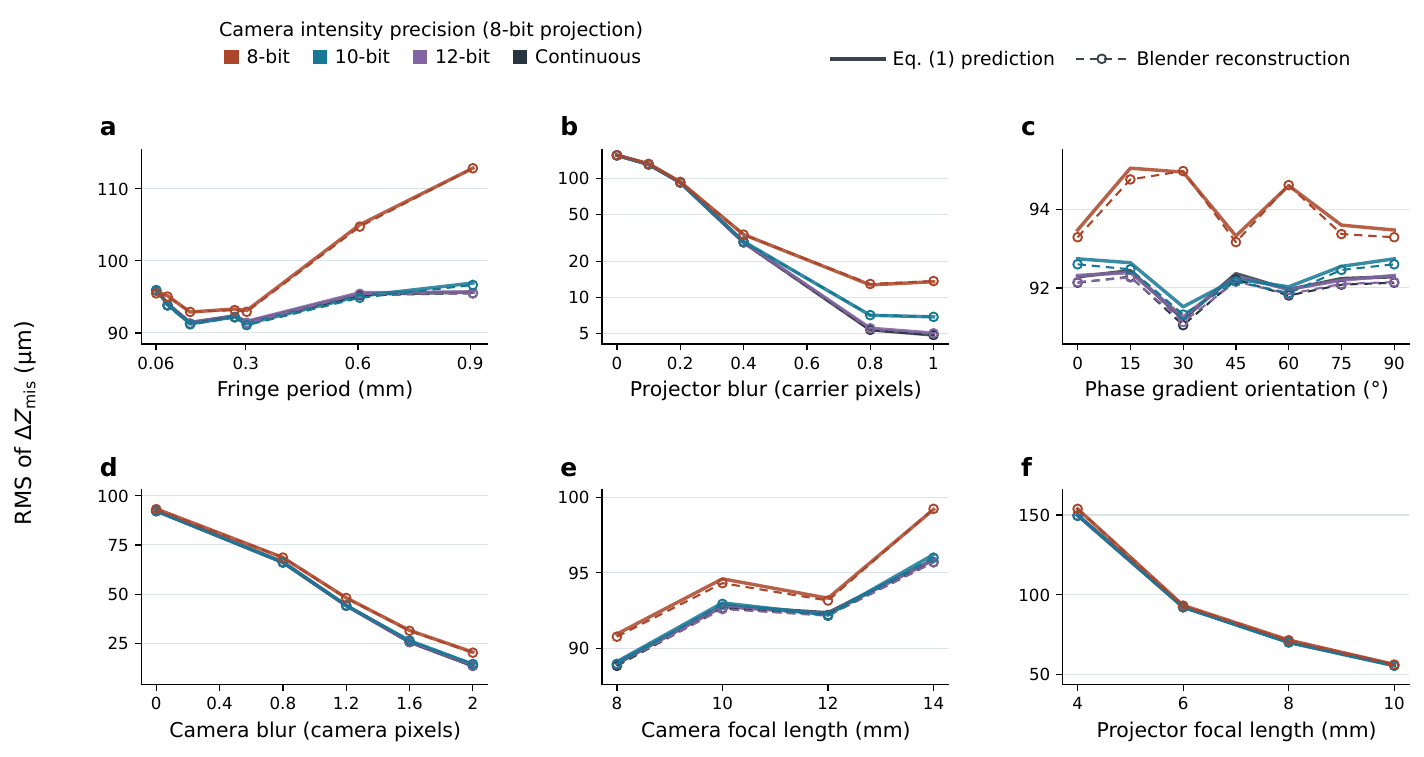}
\caption{\BiText
  {}
  {Mismatch-induced depth bias across six parameter sweeps. Each point gives the RMS depth difference between input pixel assignment and micromirror-centre assignment over 256 sampled locations. Solid lines show the predictions from Eq.~\eqref{eq:general-assignment-depth-propagation}, and dashed lines with open circles show the results from the Blender reconstructions. We varied (\textbf{a}) fringe period, (\textbf{b}) projector blur, (\textbf{c}) fringe phase gradient orientation, (\textbf{d}) camera blur, (\textbf{e}) camera focal length and (\textbf{f}) projector focal length one at a time, holding the other parameters at their baseline values (Section~\ref{subsec:simulation-experiments}). All projected patterns used 8-bit intensities. Colours distinguish 8-bit, 10-bit, 12-bit and unquantized camera intensities. Panel \textbf{b} uses a logarithmic vertical scale.}}\label{fig:section-2-1-depth-validation}
\end{figure}

\clearpage
\BiText
  {}
  {We tested whether Eq.~\eqref{eq:general-assignment-depth-propagation} predicts how the mismatch-induced depth bias varies with fringe pattern geometry and imaging conditions. For each assignment, we projected 8-bit phase-shifted fringes onto the same plane in Blender. We reconstructed depth from both image sequences using FPP with the same calibration. At each of 256 sampled locations, we subtracted the depth obtained with micromirror-centre assignment from that obtained with input pixel assignment. We compared the root-mean-square (RMS) of these differences with the RMS of the depth biases predicted at the same locations. Across 28 parameter settings and four camera precision levels, the absolute difference between the two RMS values averaged $0.14\,\mu\mathrm{m}$ and reached a maximum of $0.60\,\mu\mathrm{m}$ (Fig.~\ref{fig:section-2-1-depth-validation}).}

\subsection{%
\BiHeading
  {}
  {Experimental evaluation of the proposed fringe design and decoding methods}
}\label{subsec:reconstruction-results}\label{subsec:validation-experiments}

\BiText
  {}
  {We use micromirror-centre assignment in fringe design to account for the mismatch between the input pixel grid and the micromirror array. The decoder uses the digital reference phases at the micromirror centres to map the phases measured at each camera pixel to projector coordinates by four-neighbour interpolation (Section~\ref{subsec:phase-references-recovery}). We tested the design and decoder together against conventional FPP using a DLP4500-based projector and a camera. Each object was measured once per approach using separate fringe image sequences and the same system calibration. The gauges provided a quantitative test of reconstruction precision, while the three relief objects showed how clearly the two reconstructions reproduced corresponding feature boundaries.}

\subsubsection{%
\BiHeading
  {}
  {Validation of 3D reconstruction precision}
}\label{subsec:gauge-evaluation}

\begin{figure}[!htbp]
\centering
\includegraphics[width=\textwidth]{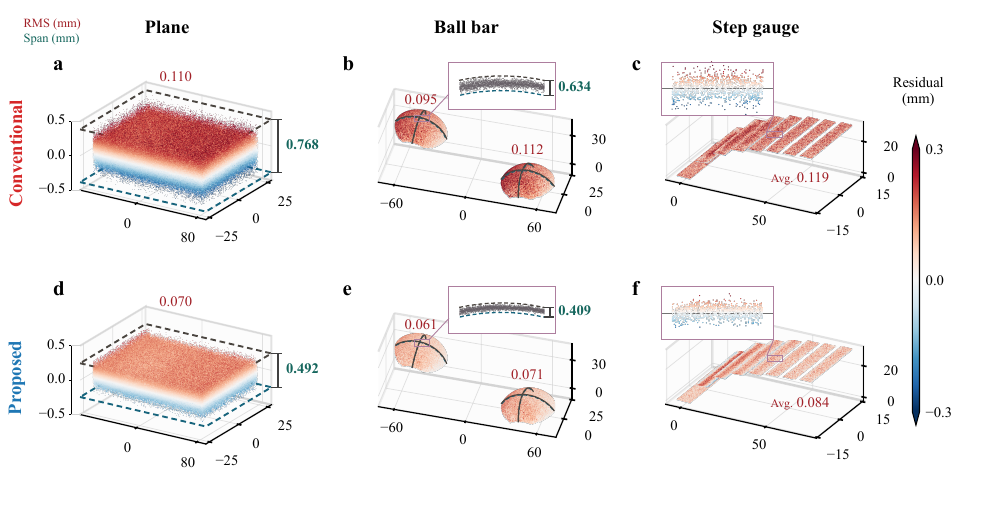}
\caption{%
\BiText
  {}
  {\textbf{Reconstruction of physical gauge artefacts.} Columns show the plane (\textbf{a,d}), ball bar (\textbf{b,e}) and eight-terrace step gauge (\textbf{c,f}), with conventional FPP above the proposed method. The three columns share a signed residual colour scale ($\pm0.3\,\mathrm{mm}$). Red values give RMS. Avg. denotes RMS pooled over all retained points across the eight terraces. Teal Span gives the peak-to-valley distance along the least-squares plane normal or, for the left sphere, the minimum-zone shell thickness. Flatness in Table~\ref{tab:physical-gauge-precision} is the minimum separation between parallel planes enclosing the same points. Insets show local profiles of the left sphere and a central terrace. Vertical deviations from the mid-radius arc are magnified threefold in the sphere insets.}
}\label{fig:section-2-2-gauges}
\end{figure}

\BiText
  {}
  {The proposed methods yielded smaller root-mean-square (RMS) deviations from the fitted surfaces than conventional FPP on all three gauge artefacts (Fig.~\ref{fig:section-2-2-gauges}, Table~\ref{tab:physical-gauge-precision}). This measure of reconstruction precision uses orthogonal residuals for the plane and each terrace of the step gauge, and radial residuals for the two spheres of the ball bar. To compare the same camera pixels, we started with pixels that had valid depth in both reconstructions and screened the initial fitting residuals once for each method using the median absolute deviation (MAD). The reported RMS values come from refitting each surface to the 3D points at pixels retained by both screens. Section~\ref{subsec:physical-acquisition-protocol} shows the gauge evaluation regions.}

\BiText
  {}
  {The RMS reduction was $36.0\%$--$36.7\%$ for the plane and the two spheres, with the planar RMS residual falling from $0.110$ to $0.070\,\mathrm{mm}$. The form errors on these surfaces fell by $35.6\%$--$36.5\%$, as measured by minimum-zone flatness for the plane and minimum-zone shell thickness for the two spheres. On the step gauge, the RMS residual was lower on each of the eight terraces (Table~\ref{tab:physical-gauge-precision}). Pooling the residuals from all retained terrace points gave RMS values of $0.119\,\mathrm{mm}$ for conventional FPP and $0.084\,\mathrm{mm}$ for the proposed methods, a reduction of $29.8\%$.}

\begin{table}[!htbp]
\centering
\caption{\BiText
  {}
  {Reconstruction precision and MAD exclusion rates for the three gauge artefacts. Exclusion rates are relative to pixels valid in both reconstructions before screening. For each terrace, numbered from left to right in the camera image, the lower rows give the jointly retained pixel count and the orthogonal RMS residual (mm) from each method's plane fit.}}
\label{tab:physical-gauge-precision}
\small
\setlength{\tabcolsep}{0pt}
\renewcommand{\arraystretch}{1.06}
\begin{tabular*}{\linewidth}{@{\extracolsep{\fill}}c@{\hspace{10pt}}c@{\hspace{5pt}}cccc@{}}
\toprule
\multicolumn{2}{c}{\multirow{2}{*}{\textbf{Metric}}} &
\multirow{2}{*}{\textbf{Plane}} & \multicolumn{2}{c}{\textbf{Ball bar}} & \multirow{2}{*}{\shortstack{\textbf{Step gauge}\\(pooled)}} \\
\cmidrule(l{2mm}r{2mm}){4-5}
& & & Left sphere & Right sphere & \\
\midrule
\multirow{3}{*}{RMS (mm)} & Conventional & 0.110 & 0.095 & 0.112 & 0.119 \\
 & Proposed & 0.070 & 0.061 & 0.071 & 0.084 \\
 & \textbf{Reduction (\%)} & \textbf{36.0} & \textbf{36.0} & \textbf{36.7} & \textbf{29.8} \\
\addlinespace[3pt]
\multirow{3}{*}{Form error (mm)} & Conventional & 0.768 & 0.634 & 0.747 &  \\
 & Proposed & 0.491 & 0.409 & 0.474 & \textendash \\
 & \textbf{Reduction (\%)} & \textbf{36.0} & \textbf{35.6} & \textbf{36.5} &  \\
\midrule
\multirow{2}{*}{Exclusion rate (\%)} & Conventional & 0.067 & 0.471 & 0.507 & 0.049 \\
 & Proposed & 0.077 & 0.378 & 0.438 & 0.036 \\
\bottomrule
\end{tabular*}
\par\smallskip
\begin{tabular*}{\linewidth}{@{\extracolsep{\fill}}l*{8}{r}@{}}
\toprule
\textbf{Terrace} & 1 & 2 & 3 & 4 & 5 & 6 & 7 & 8 \\
\midrule
Retained pixels & 30654 & 25230 & 23560 & 22164 & 21889 & 21103 & 19778 & 20207 \\
Conventional RMS & 0.10519 & 0.12509 & 0.12623 & 0.12269 & 0.12045 & 0.11899 & 0.11778 & 0.11696 \\
Proposed RMS & 0.06715 & 0.10836 & 0.09480 & 0.08456 & 0.07891 & 0.07644 & 0.07410 & 0.07545 \\
\bottomrule
\end{tabular*}
\end{table}

\clearpage
\subsubsection{%
\BiHeading
  {}
  {Reconstruction of complex surfaces}
}\label{subsec:complex-surface-reconstruction}
\begin{figure}[!htbp]
\centering
\includegraphics[width=\textwidth]{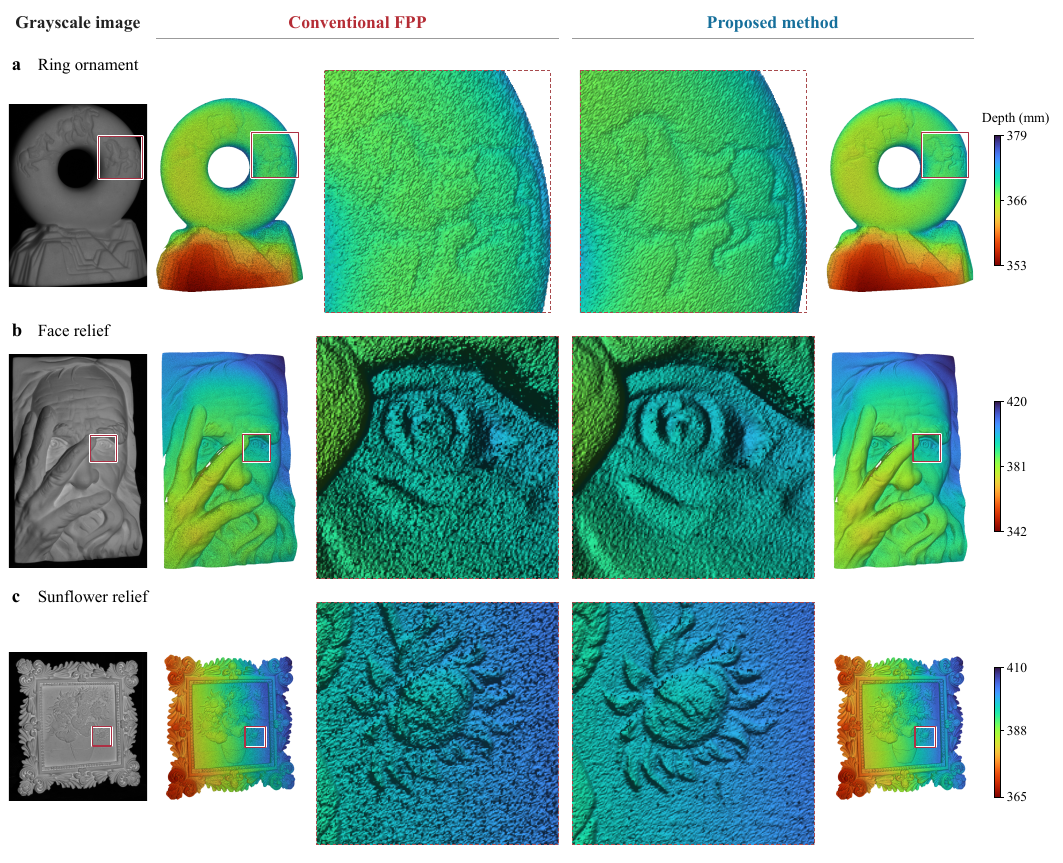}
\caption{%
\BiText
  {}
  {\textbf{Reconstruction of complex surfaces on three physical objects.} The left column shows the grayscale photographs. Matched close-ups for conventional FPP and the proposed method are shown side by side, flanked by their respective whole point clouds. The boxed features are \textbf{a} shallow relief on the ring ornament, \textbf{b} the iris outline and lower eyelid of the face relief and \textbf{c} the petals of the small flower at the lower right of the bouquet in the sunflower relief. Each pair of close-ups uses the same valid camera pixels and light direction. Colour encodes camera depth on the scale shown for each row, and shading follows the local surface normals.}
}\label{fig:section-2-2-complex-surfaces}
\end{figure}

\BiText
  {}
  {The three relief objects extend the comparison to surfaces whose local variations in height define the features to be reconstructed. We used grayscale photographs to locate corresponding features in the two reconstructions and compared their boundaries in paired close-ups rendered with the same viewpoint, lighting and depth scale (Fig.~\ref{fig:section-2-2-complex-surfaces}).}

\BiText
  {}
  {The two reconstructions yielded similar overall contours for all three objects. The proposed methods showed clearer local boundaries in the shallow relief pattern on the right side of the ring ornament (Fig.~\ref{fig:section-2-2-complex-surfaces}a) and in the selected regions of the face and sunflower reliefs (Fig.~\ref{fig:section-2-2-complex-surfaces}b,c).}

\BiText
  {}
  {Combining micromirror-centre assignment with four-neighbour decoding yielded smaller surface fitting residuals than conventional FPP on all three gauge artefacts and clearer boundaries for the selected features on all three relief objects.}

\clearpage
\clearpage
\section{%
\BiHeading
  {}
  {Discussion}
}\label{sec:discussion}

\BiText
  {}
  {Our model predicts the depth bias caused by a mismatch between the phase-assignment position and the physical centre of a projection element. If the two positions differ along the fringe phase gradient, decoding an accurately recovered phase with the designed pattern can yield a shifted projector coordinate. This shift changes the direction of the projector ray used in triangulation. Equation~\eqref{eq:general-assignment-depth-propagation} gives the local change in depth by converting the observed phase difference into a projector coordinate shift and propagating that shift through the calibrated geometry. To test this prediction, we built an FPP simulation using the diamond micromirror layout of the DLP4500. Under baseline conditions with continuous intensities, we reconstructed the same plane twice, once with input pixel assignment and once with micromirror-centre assignment. Subtracting the depth reconstructed under micromirror-centre assignment from that under input pixel assignment gave an RMS depth difference of $91.2\,\mu\mathrm{m}$ across 256 sampled points. The model predicted this depth difference at each point to first order, and the RMS discrepancy between the predicted and simulated depth differences was $0.336\,\mu\mathrm{m}$.}

\BiText
  {}
  {The mismatch-induced depth bias depends on the difference between the phases observed at the same camera pixel under the two assignments and on how that difference propagates through decoding and triangulation. Projector and camera blur change the relative contributions of neighbouring micromirrors to the fringe intensities recorded at each pixel. Increasing either blur width generally reduced the RMS mismatch-induced depth bias in our simulations (Fig.~\ref{fig:section-2-1-depth-validation}b,d). At a fixed blur width, shorter-period fringes span a wider range of phases within the same region, so spatial averaging attenuates their modulation more strongly. During decoding, longer fringe periods give a shallower phase gradient, so a given phase perturbation corresponds to a larger projector coordinate shift. This makes depth more sensitive to camera intensity quantization at longer periods. With 8-bit projection throughout the period sweep (Fig.~\ref{fig:section-2-1-depth-validation}a), the RMS depth bias was lower at the baseline period than at the shortest period for all four camera settings. At the long-period end of the sweep, the RMS depth bias rose more markedly with 8-bit acquisition, while the 10-bit and 12-bit results remained close to the unquantized curve. Triangulation converts the decoded coordinate shift into a change in depth. With the parallel optical axes used here, a longer projector focal length reduces the depth change for a given coordinate shift, consistent with the fall in RMS depth bias in Fig.~\ref{fig:section-2-1-depth-validation}f. Camera focal length and fringe orientation had smaller effects over the ranges tested. To correct the encoded phase offset caused by this mismatch, we followed the coordinate convention of Wilm et al. \CitationSlot{intro-diamond-coordinate-calibration} and used micromirror-centre assignment.}

\BiText
  {}
  {During decoding, we use the phases measured at each camera pixel to recover the corresponding projector position, which may lie between neighbouring mirror centres. Four-neighbour decoding locates this position by interpolating the reference phases from four neighbouring centres and finding where the interpolated phases match the measurements in both fringe directions. We combined these two steps for the physical measurements and compared the resulting reconstructions with conventional FPP under the same calibration. At pixels retained by both methods, the RMS fitting residuals were lower for the plane, both spheres and all eight terraces of the step gauge, indicating that the reconstructed points lay closer to their respective fitted surfaces after correction (Fig.~\ref{fig:section-2-2-gauges}). On the relief objects, local variations in height define the features of interest, so we examined how clearly their boundaries could be distinguished in the reconstructions. Both methods recovered similar overall contours. In matched close-ups of all three relief objects, the boundaries of the selected features were easier to distinguish after correction (Fig.~\ref{fig:section-2-2-complex-surfaces}).}
\section{%
\BiHeading
  {}
  {Materials and methods}
}\label{sec:materials-methods}

\subsection{%
\BiHeading
  {}
  {Modeling depth bias from phase-assignment mismatch}
}\label{subsec:optical-mixing-propagation}

\subsubsection{%
\BiHeading
  {}
  {Predicting the phase shift at a camera pixel}
}\label{subsec:coordinate-conventions}\label{subsubsec:encoding-parameter-effects}\label{subsubsec:imaging-assignment-phase}

\BiText
  {}
  {The maps $\mathcal G_{\mathrm{in}}$ and $\mathcal G_{\mathrm{ctr}}$ describe how the input pixels and micromirror centres are distributed on the projector image plane. At column $x_j$ and row $y_j$, the corresponding positions in a common physical coordinate system are}

\begin{equation}
\widetilde{\mathbf m}_j^p=\mathcal G_{\mathrm{in}}(x_j,y_j),
\qquad
\mathbf m_j^p=\mathcal G_{\mathrm{ctr}}(x_j,y_j).
\label{eq:assignment-position-maps}
\end{equation}

\BiText
  {}
  {The displacement from the mirror centre to the corresponding input pixel position is}

\begin{equation}
\Delta\mathbf m_j=\widetilde{\mathbf m}_j^p-\mathbf m_j^p.
\label{eq:assignment-position-offset}
\end{equation}

\BiText
  {}
  {For fringe direction $k$, the designed phase distribution is $\Phi_k(\mathbf m)=\mathbf g_k^{\mathsf T}\mathbf m+\phi_{0,k}$, where $\phi_{0,k}$ sets the phase origin. Under input pixel assignment, mirror $j$ encodes the design phase at the corresponding input pixel. The encoded phase offset relative to micromirror-centre assignment is therefore}

\begin{equation}
\begin{aligned}
\Delta\phi_{j,k}&=\Phi_k(\widetilde{\mathbf m}_j^p)-\Phi_k(\mathbf m_j^p)\\
 &=\mathbf g_k^{\mathsf T}\Delta\mathbf m_j
 =\frac{2\pi}{T_k}\Delta s_{j,k}.
\end{aligned}
\label{eq:ideal-arrangement-position-offset}
\end{equation}

\BiText
  {}
  {The phase offset depends only on the signed component of the displacement along the phase gradient, $\Delta s_{j,k}=\mathbf n_k^{\mathsf T}\Delta\mathbf m_j$. Along the unit vector $\mathbf n_k$, the phase increases by $2\pi$ over one fringe period $T_k$, so $\mathbf g_k=(2\pi/T_k)\mathbf n_k$.}

\BiText
  {}
  {Light from several micromirrors can reach the same camera pixel. For fringe direction $k$, let $B_{j,k}(\mathbf m^c)$ denote the amplitude of the sinusoidal intensity variation contributed by mirror $j$ at camera pixel $\mathbf m^c$. We calculate this amplitude from the visible surface region illuminated by the mirror, accounting for projector blur, camera blur and integration over the pixel area (Supplementary Section~\SupplementarySectionRef{suppsec:optical-mixing-phase-residuals}, Eq.~(S5)).}

\BiText
  {}
  {Changes in the relative amplitudes of the fringe signals can shift the recovered phase \CitationSlot{methods-spatial-intensity-mixing}. Under input pixel assignment, mirror $j$ encodes $\Phi_k(\mathbf m_j^p)+\Delta\phi_{j,k}$ (Eq.~\eqref{eq:ideal-arrangement-position-offset}). For continuous sinusoidal intensities, four-step demodulation \CitationSlot{methods-four-step-quadrature} recovers the argument of the following complex sum (Supplementary Section~\SupplementarySectionRef{suppsec:optical-mixing-phase-residuals}),}

\begin{equation}
 C_{\mathrm{in},k}=\sum_j B_{j,k}\,
 \exp\!\left\{\mathrm i\bigl[\Phi_k(\mathbf m_j^p)+\Delta\phi_{j,k}\bigr]\right\}.
\label{eq:paired-element-modulations}
\end{equation}

\BiText
  {}
  {To isolate the phase shift caused by the mismatch, we use the phase recovered under micromirror-centre assignment as the reference. Setting every $\Delta\phi_{j,k}$ to zero in Eq.~\eqref{eq:paired-element-modulations} while retaining the same modulation amplitudes gives the reference modulation $C_{\mathrm{ctr},k}$. When both modulations are nonzero, the signed shift on the correct phase branch is the phase recovered under input pixel assignment minus the reference phase,}

\begin{equation}
 \delta\phi_k=\arg\!\left(C_{\mathrm{in},k}\,\overline{C_{\mathrm{ctr},k}}\right).
\label{eq:paired-assignment-phase}
\end{equation}

\BiText
  {}
  {For continuous fringe intensities, optical blur can change the phase shift caused by the mismatch only if the contributing micromirrors encode different phase offsets.}

\BiText
  {}
  {To predict $\delta\phi_k$ for a camera with finite bit depth, we quantize the total intensity at the camera pixel at each phase step. For each phase assignment, demodulating the four quantized intensities gives the corresponding complex modulation in Eq.~\eqref{eq:paired-assignment-phase} (Supplementary Section~\SupplementarySectionRef{suppsec:optical-mixing-phase-residuals}).}

\subsubsection{%
\BiHeading
  {}
  {From observed phase shifts to depth bias}
}\label{subsubsec:focal-geometry-effects}

\BiText
  {}
  {We first convert the phase shifts observed at a camera pixel into a shift in the projector coordinates used for triangulation. For each fringe direction $k$, we decode the recovered phase using the designed phase distribution. Because the design phase varies linearly with projector position, each phase shift from Eq.~\eqref{eq:paired-assignment-phase} gives one constraint on the coordinate shift $\delta\mathbf m^p$, namely $\delta\phi_k=\mathbf g_k^{\mathsf T}\delta\mathbf m^p$. The two observed phase shifts form the vector $\delta\boldsymbol\phi=(\delta\phi_1,\delta\phi_2)^{\mathsf T}$. When the two phase gradients are linearly independent, the solution is}

\begin{equation}
 \mathbf G_{\mathrm{ideal}}=
 \begin{bmatrix}\mathbf g_1^{\mathsf T}\\ \mathbf g_2^{\mathsf T}\end{bmatrix},\qquad
 \delta\mathbf m^p=\mathbf G_{\mathrm{ideal}}^{-1}\delta\boldsymbol\phi .
\label{eq:paired-assignment-coordinate}
\end{equation}

\BiText
  {}
  {The coordinate shift $\delta\mathbf m^p$ changes the projector ray used in triangulation and can therefore bias the reconstructed depth.}

\begin{equation}
 \Delta Z_{\mathrm{mis}}=
 \bigl[\mathcal T_c(\widehat{\mathbf m}_{\mathrm{ctr}}^p+\delta\mathbf m^p)
       -\mathcal T_c(\widehat{\mathbf m}_{\mathrm{ctr}}^p)\bigr]_Z .
 \label{eq:paired-assignment-depth-difference}
\end{equation}

\BiText
  {}
  {Here $\widehat{\mathbf m}_{\mathrm{ctr}}^p$ is the reference projector position decoded under micromirror-centre assignment. We hold the camera pixel and calibration parameters fixed and expand the triangulation function $\mathcal T_c$ to first order about this position. For a small projector coordinate shift $\delta\mathbf m^p$, the depth component of the linear term $\mathbf J_{\mathcal T,m}\,\delta\mathbf m^p$ approximates the depth bias in Eq.~\eqref{eq:paired-assignment-depth-difference}.}

\begin{equation}
 \Delta Z_{\mathrm{mis}}
 \simeq\bigl[\mathbf J_{\mathcal T,m}\,\delta\mathbf m^p\bigr]_Z,\qquad
 \mathbf J_{\mathcal T,m}=
 \left.\frac{\partial\mathcal T_c}{\partial\mathbf m^p}
 \right|_{\widehat{\mathbf m}_{\mathrm{ctr}}^p}.
 \label{eq:paired-depth-linearization}
\end{equation}

\BiText
  {}
  {Substituting Eq.~\eqref{eq:paired-assignment-coordinate} into Eq.~\eqref{eq:paired-depth-linearization} gives Eq.~\eqref{eq:general-assignment-depth-propagation}, which predicts the depth bias caused by the mismatch directly from the observed phase shifts.}

\ifPaperChinese\clearpage\fi
\subsection{%
\BiHeading
  {}
  {Fringe design and projector-coordinate recovery guided by the error model}
}\label{subsec:phase-references-recovery}
\BiText
  {}
  {Equation~\eqref{eq:ideal-arrangement-position-offset} shows that input pixel assignment introduces an encoded phase offset when the displacement from the micromirror centre to the corresponding input pixel has a nonzero component along the phase gradient. To avoid this offset, we use micromirror-centre assignment to encode the design phase at each mirror's physical centre, drawing on earlier studies of projector pixel arrangement and pixel remapping~\CitationSlot{methods-remapping-design-inspiration}. The fringe sequences provide digital reference phases only at the micromirror centres, but the projector position corresponding to a camera pixel can lie between them. We therefore interpolate the reference phases within the cell formed by four neighbouring centres to find the point where the phases in both fringe directions match the camera measurements.}

\subsubsection{%
\BiHeading
  {}
  {Fringe design using the mapping to physical micromirror centres}
}\label{subsubsec:physical-centre-fringe-generation}
\BiText
  {}
  {Evaluating the designed phase distribution $\Phi_k$ at the physical centre $\mathbf m_j^p$ of mirror $j$ gives the fringe phase assigned to that mirror for direction $k$,}
\begin{equation}
\phi_{j,k}=\Phi_k(\mathbf m_j^p)
=\mathbf g_k^{\mathsf T}\mathcal G_{\mathrm{ctr}}(x_j,y_j)+\phi_{0,k}.
\label{eq:physical-layout-fringe-intensity}
\end{equation}
\BiText
  {}
  {At each phase step, we add the prescribed shift to $\phi_{j,k}$ and evaluate the sinusoidal fringe intensity at the resulting phase. The intensity is then quantized to an eight-bit grey level and written to the address $(x_j,y_j)$ of mirror $j$ in the current frame. Repeating this calculation across mirrors and phase steps yields one sequence of digital fringe patterns for each of the two linearly independent phase gradients $\mathbf g_1$ and $\mathbf g_2$.}

\begin{figure}[!htbp]
\centering
\includegraphics[width=\textwidth]{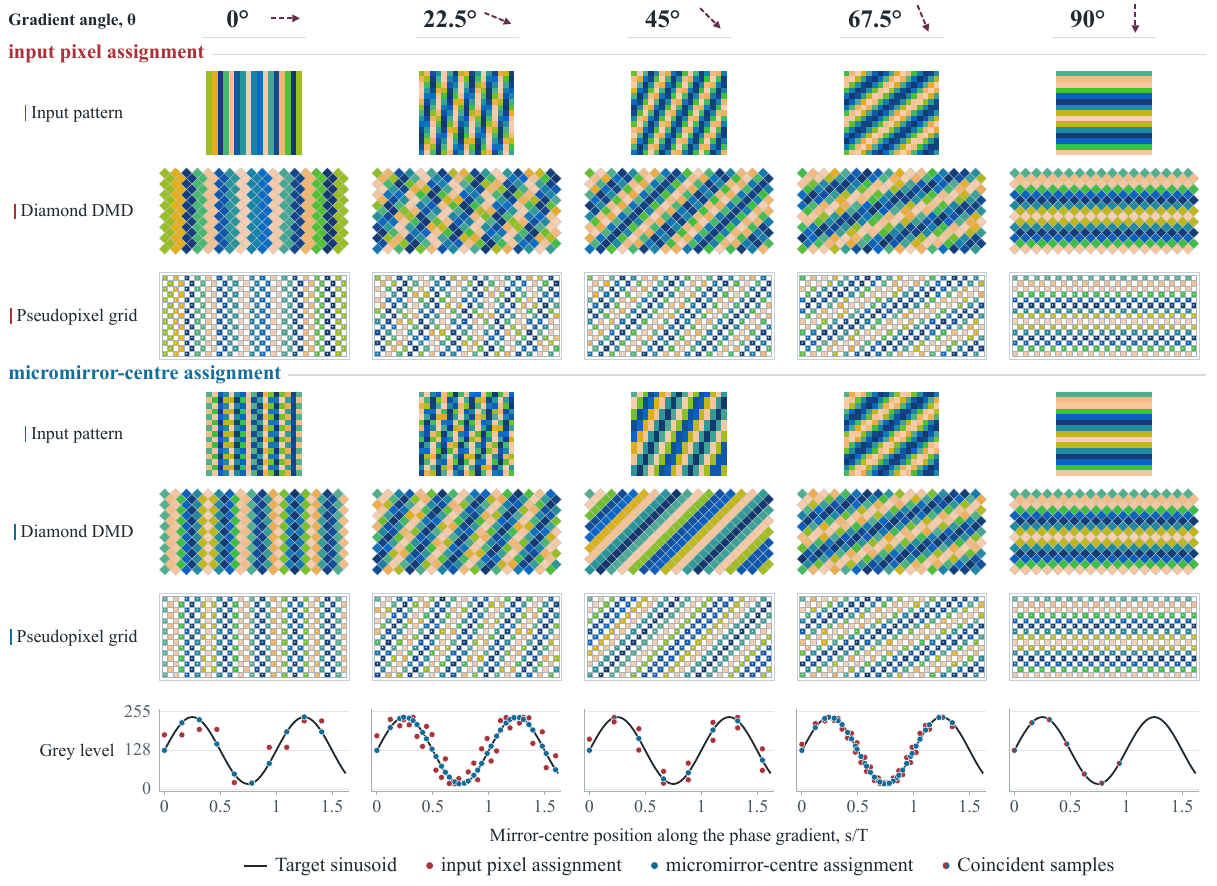}
\caption{%
\BiText
  {}
  {Effect of the phase-assignment position on diamond-DMD fringe patterns.}
\BiText
  {}
  {Each column shows a different angle between the phase gradient and the positive horizontal axis of the array. Arrows indicate the gradient direction. The upper and lower groups show input pixel assignment and micromirror-centre assignment, respectively. In each group, the first-frame grey levels are shown on the input pattern, the diamond micromirror array and the rectangular pseudopixel grid, from top to bottom. Dots on the pseudopixel grid mark mirror centres. Blank sites have no corresponding mirror.}
\BiText
  {}
  {The profiles at the bottom show grey level against mirror-centre position $s$ along the gradient, normalized by the fringe period $T$. The black line is the target sinusoid. Red and blue points show the grey levels written to the same 35 mirrors under input pixel assignment and micromirror-centre assignment, respectively. Two-colour points mark coincident samples.}
}\label{fig:design-reference}
\end{figure}

\BiText
  {}
  {Figure~\ref{fig:design-reference} compares input pixel assignment and micromirror-centre assignment on the diamond micromirror array of the DLP4500. Let $a$ denote the spacing of the rectangular pseudopixel grid, with column $x_j$ and row $y_j$ indexed from zero. Substituting the staggered mirror-centre coordinates into Eq.~\eqref{eq:physical-layout-fringe-intensity} gives the phase for a fringe pattern of period $T_k$ with its phase gradient at an angle $\theta_k$ to the positive horizontal axis of the array,}
\begin{subequations}
\renewcommand*{\theHequation}{\theparentequation.\alph{equation}}
\begin{align}
\mathcal G_{\mathrm{ctr}}(x_j,y_j)
  &= a\bigl(2x_j+(y_j\bmod 2),\,y_j\bigr)^{\mathsf T}, \label{eq:dlp4500-mirror-centre} \\
\phi_{j,k}
  &= \frac{2\pi a}{T_k}
     \bigl[(2x_j+(y_j\bmod 2))\cos\theta_k+y_j\sin\theta_k\bigr]+\phi_{0,k}. \label{eq:dlp4500-assigned-phase}
\end{align}
\end{subequations}
\BiText
  {}
  {Under input pixel assignment, the horizontal coordinate is $a(2x_j+\tfrac12)$ on every row. The displacement between the input pixel and its corresponding micromirror centre contributes to the phase difference only through its component along the phase gradient (Eq.~\eqref{eq:ideal-arrangement-position-offset}). At $0^\circ$, the horizontal displacement is parallel to the phase gradient. When plotted at the physical mirror-centre positions, the first-frame grey levels from input pixel assignment deviate from the target sinusoid, whereas those from micromirror-centre assignment match its eight-bit quantized values. At $90^\circ$, the displacement is perpendicular to the phase gradient, and both assignments give the same grey level at each mirror.}

\BiText
  {}
  {The eight-bit grey levels written to each address also provide the phase references for the corresponding mirror centre. Demodulating and unwrapping the sequence for each direction gives the two absolute reference phases at $\mathbf m_j^p$, $\Phi_{\mathrm{ref},1}^p(\mathbf m_j^p)$ and $\Phi_{\mathrm{ref},2}^p(\mathbf m_j^p)$. Quantizing the grey levels can shift the encoded phase away from its design value in Eq.~\eqref{eq:physical-layout-fringe-intensity}, so coordinate recovery uses the reference phases decoded from the eight-bit patterns (Supplementary Section~\SupplementarySectionRef{suppsec:digital-phase-reference}).}

\ifPaperChinese\newpage\fi
\subsubsection{%
\BiHeading
  {}
  {Four-neighbour coordinate recovery using digital phase references}
}\label{subsubsec:measured-phase-query-reconstruction}
\BiText
  {}
  {At each valid camera pixel, we demodulate and unwrap the captured sequence for each fringe direction to obtain the measured absolute phases $\widehat q_1$ and $\widehat q_2$. We recover the corresponding projector position by interpolating the digital reference phases from four neighbouring mirror centres and finding where both interpolated phases match the measured values.}

\BiText
  {}
  {For each candidate cell selected as described in Supplementary Section~\SupplementarySectionRef{suppsec:digital-phase-reference}, we locate the points on its boundary where the reference phase for fringe direction $k$ equals $\widehat q_k$. If the reference phases at the endpoints $\mathbf p_a,\mathbf p_b$ of edge $e$ are distinct and bracket $\widehat q_k$ on the same continuous branch, linear interpolation gives the fractional distance $t_{k,e}$ from $\mathbf p_a$ and the crossing $\mathbf m_{k,e}^p$,}
\begin{equation}
\begin{aligned}
t_{k,e}&=\frac{\widehat q_k-\Phi_{\mathrm{ref},k}^p(\mathbf p_a)}
 {\Phi_{\mathrm{ref},k}^p(\mathbf p_b)-\Phi_{\mathrm{ref},k}^p(\mathbf p_a)},\\
\mathbf m_{k,e}^p&=\mathbf p_a+t_{k,e}(\mathbf p_b-\mathbf p_a),
\qquad 0\le t_{k,e}\le1.
\end{aligned}
\label{eq:diamond-local-edge-crossing}
\end{equation}

\BiText
  {}
  {Joining the two boundary crossings from Eq.~\eqref{eq:diamond-local-edge-crossing} gives one local iso-phase segment for each direction. Their intersection within the cell gives the projector position $\widehat{\mathbf m}_{\mathrm{phys}}^p$, which we pair with the corresponding camera pixel for triangulation. For constant, nonparallel phase gradients, the two segments intersect at the true position inside the cell when the vertex reference phases and the measured phases are exact. Under these conditions, four-neighbour interpolation has a strictly smaller two-dimensional localization error than one-dimensional lookup whenever either directional lookup coordinate is in error (proof in Supplementary Section~\SupplementarySectionRef{suppsec:within-cell-localization-error}).}

\begin{figure}[!htbp]
\centering
\includegraphics[width=\textwidth]{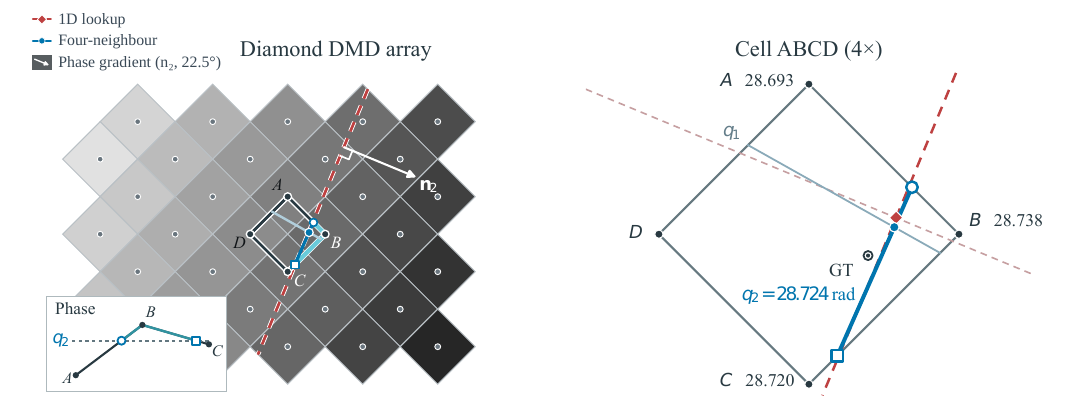}
\caption{%
\BiText
  {}
  {Edge interpolation and two-dimensional projector-coordinate recovery on a diamond DMD.}
\BiText
  {}
  {Here $q_1$ and $q_2$ denote the measured phases $\widehat q_1$ and $\widehat q_2$ at one camera pixel. In the plane simulation, the phase gradients lie at $-67.5^\circ$ and $22.5^\circ$ from the positive horizontal array axis, both with a fringe period of $0.9072\,\mathrm{mm}$. The array shows the first phase-shifted pattern of the second set with a linear contrast stretch. The white arrow marks its gradient $\mathbf n_2$. The lower-left profile shows the reference phase interpolated along $AB$ and then $BC$. The horizontal line at $q_2$ crosses the profile on $AB$ (open circle) and $BC$ (open square).}
\BiText
  {}
  {The right panel shows the same cell $ABCD$ at four times the linear scale. Values beside the vertices are reference phases for the second set in radians. The blue dot marks the intersection of the two local iso-phase segments and the red diamond the intersection of the two lookup lines. GT is the ground-truth projector position obtained from scene depth and calibrated geometry. For this pixel, the Euclidean distances to GT are 0.2575 native projector-coordinate units for four-neighbour interpolation and 0.3137 for the one-dimensional lookup.}
}\label{fig:phase-coordinate-recovery}
\end{figure}

\BiText
  {}
  {Figure~\ref{fig:phase-coordinate-recovery} illustrates four-neighbour coordinate recovery on a diamond DMD for one camera pixel in the plane simulation. In cell $ABCD$, the segment for $\widehat q_2$ joins the crossings on edges $AB$ and $BC$ and intersects the segment for $\widehat q_1$ at the blue dot. For this pixel, the blue dot lies closer to ground truth than the one-dimensional lookup estimate (red diamond) obtained from the same measured phases and digital references. Supplementary Fig.~S2 compares the two methods pixel by pixel across fringe directions.}

\subsection{%
\BiHeading
  {}
  {Experimental validation}
}\label{subsec:experimental-validation}

\subsubsection{%
\BiHeading
  {}
  {Simulation study}
}\label{subsec:simulation-experiments}
\label{subsec:simulation-configuration-protocol}
\label{subsec:simulated-imaging-recovery}

\BiText
  {}
  {We used a simulated plane to test whether Eq.~\eqref{eq:general-assignment-depth-propagation} predicts the depth bias caused by a mismatch in phase-assignment position. We reconstructed the same plane under both assignments and subtracted the depth obtained with micromirror-centre assignment from that obtained with input pixel assignment. At baseline, we retained floating-point intensities in both the projected patterns and the camera images and compared this depth difference with the prediction at each of 256 camera pixels. To obtain the prediction, we evaluated the triangulation Jacobian by central differences at the projector coordinates predicted under micromirror-centre assignment. Figure~\ref{fig:section-2-1-depth-validation} extends this comparison across fringe parameters and imaging conditions. We projected 8-bit patterns and compared the RMS of the predicted depth biases with the RMS of the reconstructed depth differences at each setting.}

\BiText
  {}
  {We used the open-source structured-light simulator we developed \CitationSlot{experiments-blender-simulation-platform} in Blender to model the diamond layout of the DLP4500 micromirrors \CitationSlot{results-dlp4500-diamond-layout}. We set the micromirror pitch in the simulation to $7.56\,\mu\mathrm m$. The camera and projector had parallel optical axes and a horizontal baseline of $150\,\mathrm{mm}$. The plane was perpendicular to the optical axes and $250\,\mathrm{mm}$ from the camera centre. For both assignments, we determined the fringe order from the calibrated geometry of the known plane. In the sweeps, we varied one parameter at a time and held the others at their baseline values. The baseline fringe period was $0.270475\,\mathrm{mm}$, with phase-gradient directions of $-45^\circ$ and $45^\circ$. Projector blur was $0.2$ carrier pixels, camera blur was zero, and the camera and projector focal lengths were $12$ and $6\,\mathrm{mm}$, respectively.}

\subsubsection{%
\BiHeading
  {}
  {Physical experiments}
}\label{subsec:physical-acquisition-protocol}
\label{subsec:calibration-reconstruction-evaluation}

\BiText
  {}
  {We used physical measurements to test whether combining micromirror-centre assignment with four-neighbour decoding improves reconstruction precision. Using a DLP4500-based projector and a DAHENG IMAGING ME2P-series camera, we acquired one fringe image sequence per object for conventional FPP and one for the proposed method. We matched the magnitude of the fringe spatial frequency in the micromirror plane by setting the period to 40 input pixels for input pixel assignment and approximately 50.596 native micromirror coordinate units for micromirror-centre assignment. The phase gradients were oriented at $\pm45^\circ$ in each design's coordinate system. Both reconstructions used the same calibration obtained from ten views of a circular-dot board, with the projector intrinsics expressed in each decoder's coordinate system.}

\begin{figure}[!htbp]
\centering
\includegraphics[width=\linewidth]{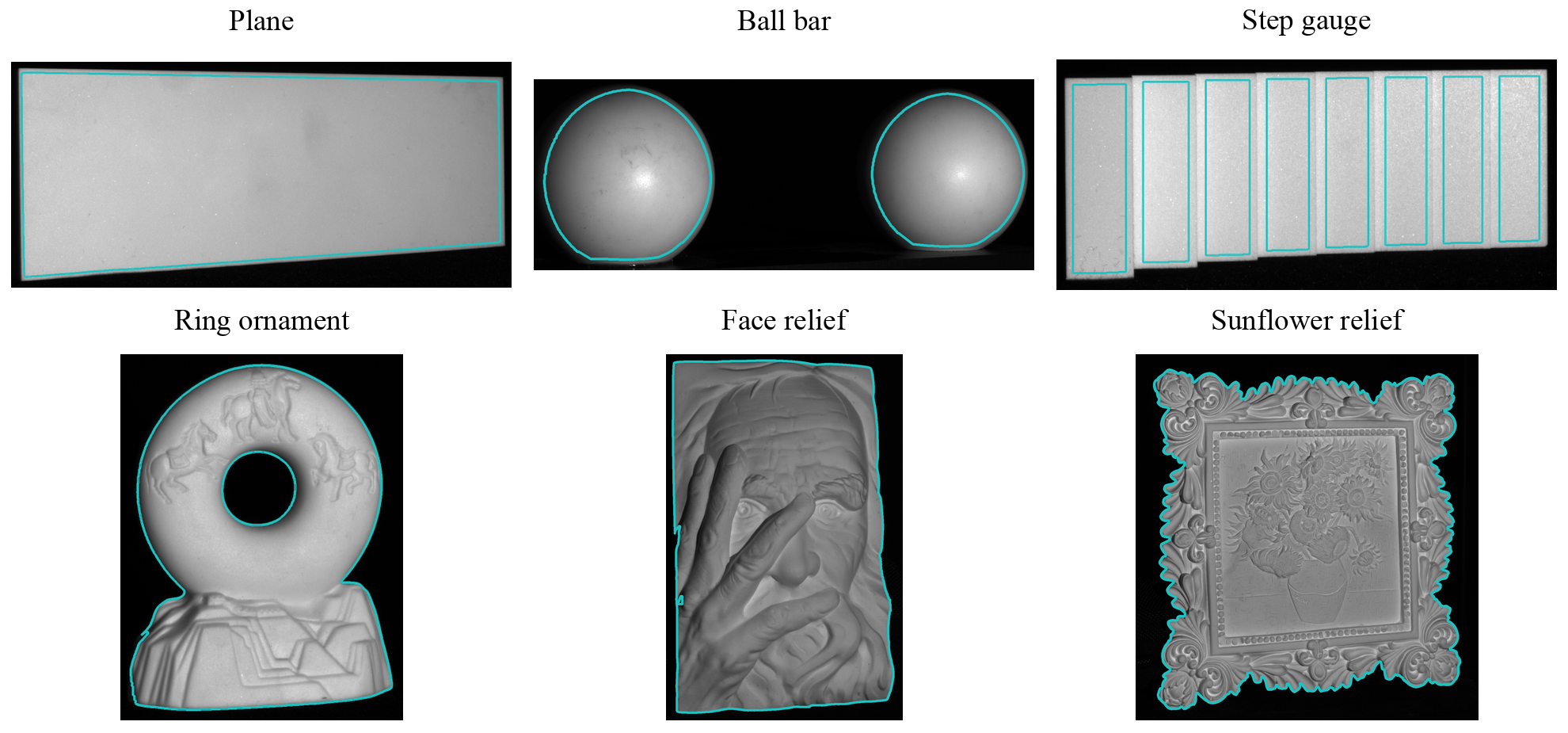}
\caption{\BiText
  {}
  {Evaluation regions on the physical objects. From left to right, the top row shows the plane gauge, ball bar and eight-terrace step gauge. The bottom row shows the ring ornament, face relief and sunflower relief. Cyan outlines mark the initial evaluation regions in the camera images.}}\label{fig:gauge-evaluation-regions}
\end{figure}

\ifPaperChinese\else\clearpage\fi
\BiText
  {}
  {Both reconstructions used the same evaluation regions (Fig.~\ref{fig:gauge-evaluation-regions}). For the ball bar, we delineated each visible spherical cap along its boundary with the mount in the reference image.}

\begin{samepage}
\BiText
  {}
  {To screen the surface-fitting residuals for each gauge, we initialized each plane or sphere fit by least median of squares \CitationSlot{experiments-gauge-lmeds} and refined it by iteratively reweighted least squares using Tukey weights with a tuning constant of 4.685 \CitationSlot{experiments-gauge-tukey-irls}. After convergence, we calculated modified Z-scores from the MAD of the residuals and retained points with an absolute score of at most 3.5 \CitationSlot{experiments-gauge-modified-z}. Using the points retained in both reconstructions, we evaluated the flatness of the plane gauge and the form deviation of the two ball-bar spheres according to the minimum-zone criterion \CitationSlot{experiments-iso-10360-13-geometric-characteristics}.}
\par\end{samepage}

\subsection*{%
\BiHeading
  {}
  {Code availability}
}\label{sec:code-availability}

\BiText
  {}
  {The code for fringe generation, 3D reconstruction and geometric evaluation is available at \url{https://github.com/dspangpang/micromirror-aware-phase-matching}. The repository also provides the Blender simulation environment, experimental configurations and instructions for reproducing the results.}

\subsection*{%
\BiHeading
  {}
  {Data availability}
}\label{sec:data-availability}

\BiText
  {}
  {Numerical reference values for selected figure and table comparisons are available in the \href{https://github.com/dspangpang/micromirror-aware-phase-matching/tree/main/source-data}{source-data directory of the project repository}.}
\BiText
  {}
  {The \href{https://github.com/dspangpang/micromirror-aware-phase-matching\#measured-data}{data section of the project repository} links to the original camera frames from the measurement and calibration experiments, evaluation masks and acquisition settings. The simulation images can be regenerated using the Blender environment and configurations in the repository.}

\BiText
  {}
  {Supplementary Information is provided as an ancillary file with this preprint.}

\ifPaperHasCitations
  \nocite{zhang2012complementarygray}

\fi
\backmatter
\bmhead{\BiHeading
  {}
  {Acknowledgements}}
\BiText
  {}
  {This work was supported by the National Key Research and Development Program of China (2021YFC2202404) and the National Natural Science Foundation of China (62275020).}

\bmhead{\BiHeading
  {}
  {Author contributions}}
\BiText
  {}
  {Zhizhou Jia conducted the main research and prepared the manuscript.}
\BiText
  {}
  {Yu Zhang, Mengyang Ma and Yuetao Li contributed through scientific discussions.}
\BiText
  {}
  {Shenzhen Lv reviewed the full manuscript and suggested revisions.}
\BiText
  {}
  {Qun Hao provided project support and funding for this study.}
\BiText
  {}
  {Shaohui Zhang, the corresponding author, proposed the conceptual framework for the study, contributed to scientific discussions and provided funding for the project.}

\bmhead{\BiHeading
  {}
  {Conflict of interest}}
\BiText
  {}
  {The authors declare no competing interests.}

\begin{thebibliography}{26}
\ifx \bisbn   \undefined \def \bisbn  #1{ISBN #1}\fi
\ifx \binits  \undefined \def \binits#1{#1}\fi
\ifx \bauthor  \undefined \def \bauthor#1{#1}\fi
\ifx \batitle  \undefined \def \batitle#1{#1}\fi
\ifx \bjtitle  \undefined \def \bjtitle#1{#1}\fi
\ifx \bvolume  \undefined \def \bvolume#1{\textbf{#1}}\fi
\ifx \byear  \undefined \def \byear#1{#1}\fi
\ifx \bissue  \undefined \def \bissue#1{#1}\fi
\ifx \bfpage  \undefined \def \bfpage#1{#1}\fi
\ifx \blpage  \undefined \def \blpage #1{#1}\fi
\ifx \burl  \undefined \def \burl#1{\textsf{#1}}\fi
\ifx \doiurl  \undefined \def \doiurl#1{\url{https://doi.org/#1}}\fi
\ifx \betal  \undefined \def \betal{\textit{et al.}}\fi
\ifx \binstitute  \undefined \def \binstitute#1{#1}\fi
\ifx \binstitutionaled  \undefined \def \binstitutionaled#1{#1}\fi
\ifx \bctitle  \undefined \def \bctitle#1{#1}\fi
\ifx \beditor  \undefined \def \beditor#1{#1}\fi
\ifx \bpublisher  \undefined \def \bpublisher#1{#1}\fi
\ifx \bbtitle  \undefined \def \bbtitle#1{#1}\fi
\ifx \bedition  \undefined \def \bedition#1{#1}\fi
\ifx \bseriesno  \undefined \def \bseriesno#1{#1}\fi
\ifx \blocation  \undefined \def \blocation#1{#1}\fi
\ifx \bsertitle  \undefined \def \bsertitle#1{#1}\fi
\ifx \bsnm \undefined \def \bsnm#1{#1}\fi
\ifx \bsuffix \undefined \def \bsuffix#1{#1}\fi
\ifx \bparticle \undefined \def \bparticle#1{#1}\fi
\ifx \barticle \undefined \def \barticle#1{#1}\fi
\bibcommenthead
\ifx \bconfdate \undefined \def \bconfdate #1{#1}\fi
\ifx \botherref \undefined \def \botherref #1{#1}\fi
\ifx \url \undefined \def \url#1{\textsf{#1}}\fi
\ifx \bchapter \undefined \def \bchapter#1{#1}\fi
\ifx \bbook \undefined \def \bbook#1{#1}\fi
\ifx \bcomment \undefined \def \bcomment#1{#1}\fi
\ifx \oauthor \undefined \def \oauthor#1{#1}\fi
\ifx \citeauthoryear \undefined \def \citeauthoryear#1{#1}\fi
\ifx \endbibitem  \undefined \def \endbibitem {}\fi
\ifx \bconflocation  \undefined \def \bconflocation#1{#1}\fi
\ifx \arxivurl  \undefined \def \arxivurl#1{\textsf{#1}}\fi
\csname PreBibitemsHook\endcsname

\bibitem[\protect\citeauthoryear{Geng}{2011}]{geng2011structuredlight}
\begin{barticle}
\bauthor{\bsnm{Geng}, \binits{J.}}:
\batitle{Structured-light 3d surface imaging: A tutorial}.
\bjtitle{Advances in Optics and Photonics}
\bvolume{3}(\bissue{2}),
\bfpage{128}--\blpage{160}
(\byear{2011})
\doiurl{10.1364/AOP.3.000128}
\end{barticle}
\endbibitem

\bibitem[\protect\citeauthoryear{Xu and Zhang}{2020}]{xu2020fppstatus}
\begin{barticle}
\bauthor{\bsnm{Xu}, \binits{J.}},
\bauthor{\bsnm{Zhang}, \binits{S.}}:
\batitle{Status, challenges, and future perspectives of fringe projection
  profilometry}.
\bjtitle{Optics and Lasers in Engineering}
\bvolume{135},
\bfpage{106193}
(\byear{2020})
\doiurl{10.1016/j.optlaseng.2020.106193}
\end{barticle}
\endbibitem

\bibitem[\protect\citeauthoryear{Zuo et~al.}{2018}]{zuo2018pspreview}
\begin{barticle}
\bauthor{\bsnm{Zuo}, \binits{C.}},
\bauthor{\bsnm{Feng}, \binits{S.}},
\bauthor{\bsnm{Huang}, \binits{L.}},
\bauthor{\bsnm{Tao}, \binits{T.}},
\bauthor{\bsnm{Yin}, \binits{W.}},
\bauthor{\bsnm{Chen}, \binits{Q.}}:
\batitle{Phase shifting algorithms for fringe projection profilometry: A
  review}.
\bjtitle{Optics and Lasers in Engineering}
\bvolume{109},
\bfpage{23}--\blpage{59}
(\byear{2018})
\doiurl{10.1016/j.optlaseng.2018.04.019}
\end{barticle}
\endbibitem

\bibitem[\protect\citeauthoryear{Zhang}{2018}]{zhang2018absolutephase}
\begin{barticle}
\bauthor{\bsnm{Zhang}, \binits{S.}}:
\batitle{Absolute phase retrieval methods for digital fringe projection
  profilometry: A review}.
\bjtitle{Optics and Lasers in Engineering}
\bvolume{107},
\bfpage{28}--\blpage{37}
(\byear{2018})
\doiurl{10.1016/j.optlaseng.2018.03.003}
\end{barticle}
\endbibitem

\bibitem[\protect\citeauthoryear{Lv et~al.}{2022}]{lv2022opte3}
\begin{barticle}
\bauthor{\bsnm{Lv}, \binits{S.}},
\bauthor{\bsnm{Tang}, \binits{D.}},
\bauthor{\bsnm{Zhang}, \binits{X.}},
\bauthor{\bsnm{Yang}, \binits{D.}},
\bauthor{\bsnm{Deng}, \binits{W.}},
\bauthor{\bsnm{Qian}, \binits{K.}}:
\batitle{Fringe projection profilometry method with high efficiency, precision,
  and convenience: theoretical analysis and development}.
\bjtitle{Optics Express}
\bvolume{30}(\bissue{19}),
\bfpage{33515}--\blpage{33537}
(\byear{2022})
\doiurl{10.1364/OE.467502}
\end{barticle}
\endbibitem

\bibitem[\protect\citeauthoryear{Zhang and Huang}{2006}]{zhang2006calibration}
\begin{barticle}
\bauthor{\bsnm{Zhang}, \binits{S.}},
\bauthor{\bsnm{Huang}, \binits{P.S.}}:
\batitle{Novel method for structured light system calibration}.
\bjtitle{Optical Engineering}
\bvolume{45}(\bissue{8}),
\bfpage{083601}
(\byear{2006})
\doiurl{10.1117/1.2336196}
\end{barticle}
\endbibitem

\bibitem[\protect\citeauthoryear{Lv and Qian}{2023}]{lv2023precision}
\begin{barticle}
\bauthor{\bsnm{Lv}, \binits{S.}},
\bauthor{\bsnm{Qian}, \binits{K.}}:
\batitle{Modeling the measurement precision of fringe projection profilometry}.
\bjtitle{Light: Science \& Applications}
\bvolume{12},
\bfpage{257}
(\byear{2023})
\doiurl{10.1038/s41377-023-01294-0}
\end{barticle}
\endbibitem

\bibitem[\protect\citeauthoryear{{Texas
  Instruments}}{2022}]{ti2022dlp4500datasheet}
\begin{botherref}
\oauthor{\bsnm{{Texas Instruments}}}:
DLP4500 0.45 WXGA Digital Micromirror Device Datasheet.
Texas Instruments,
(2022).
Texas Instruments.
\url{https://www.ti.com/lit/ds/symlink/dlp4500.pdf}
\end{botherref}
\endbibitem

\bibitem[\protect\citeauthoryear{Wilm et~al.}{2014}]{wilm2014dlpcalibration}
\begin{bchapter}
\bauthor{\bsnm{Wilm}, \binits{J.}},
\bauthor{\bsnm{Olesen}, \binits{O.V.}},
\bauthor{\bsnm{Larsen}, \binits{R.}}:
\bctitle{Accurate and simple calibration of {DLP} projector systems}.
In: \bbtitle{Emerging Digital Micromirror Device Based Systems and Applications
  VI}.
\bsertitle{Proceedings of SPIE},
vol. \bseriesno{8979},
p. \bfpage{897909}
(\byear{2014}).
\doiurl{10.1117/12.2038687}
\end{bchapter}
\endbibitem

\bibitem[\protect\citeauthoryear{Hyun and Zhang}{2020}]{hyun2020pixelshape}
\begin{barticle}
\bauthor{\bsnm{Hyun}, \binits{J.-S.}},
\bauthor{\bsnm{Zhang}, \binits{S.}}:
\batitle{Influence of projector pixel shape on ultrahigh-resolution 3d shape
  measurement}.
\bjtitle{Optics Express}
\bvolume{28}(\bissue{7}),
\bfpage{9510}--\blpage{9520}
(\byear{2020})
\doiurl{10.1364/OE.389331}
\end{barticle}
\endbibitem

\bibitem[\protect\citeauthoryear{Luo et~al.}{2026}]{luo2026diamondpmp}
\begin{barticle}
\bauthor{\bsnm{Luo}, \binits{J.}},
\bauthor{\bsnm{Cheng}, \binits{X.}},
\bauthor{\bsnm{Wan}, \binits{T.}},
\bauthor{\bsnm{Li}, \binits{Y.}}:
\batitle{The impact of diamond pixel {DLP} projector on the accuracy of {PMP}
  system and its improvement}.
\bjtitle{Opto-Electronic Engineering}
\bvolume{53}(\bissue{3}),
\bfpage{250290}
(\byear{2026})
\doiurl{10.12086/oee.2026.250290}
\end{barticle}
\endbibitem

\bibitem[\protect\citeauthoryear{Guo et~al.}{2025}]{guo2025depixelating}
\begin{barticle}
\bauthor{\bsnm{Guo}, \binits{W.}},
\bauthor{\bsnm{Huntley}, \binits{J.M.}},
\bauthor{\bsnm{Coggrave}, \binits{C.R.}},
\bauthor{\bsnm{Ruiz}, \binits{P.D.}}:
\batitle{De-pixelating phase mask for digital fringe projection}.
\bjtitle{Optics and Lasers in Engineering}
\bvolume{186},
\bfpage{108787}
(\byear{2025})
\doiurl{10.1016/j.optlaseng.2024.108787}
\end{barticle}
\endbibitem

\bibitem[\protect\citeauthoryear{Lv et~al.}{2026}]{lv2026unified}
\begin{barticle}
\bauthor{\bsnm{Lv}, \binits{S.}},
\bauthor{\bsnm{Huang}, \binits{N.}},
\bauthor{\bsnm{Zou}, \binits{Y.}},
\bauthor{\bsnm{Liu}, \binits{C.}},
\bauthor{\bsnm{Long}, \binits{S.Y.}},
\bauthor{\bsnm{Tang}, \binits{D.}},
\bauthor{\bsnm{Jiang}, \binits{X.}},
\bauthor{\bsnm{Qian}, \binits{K.}}:
\batitle{On the precision models of fringe projection profilometry:
  unification, simplification and connection}.
\bjtitle{Light: Science \& Applications}
\bvolume{15},
\bfpage{232}
(\byear{2026})
\doiurl{10.1038/s41377-026-02300-x}
\end{barticle}
\endbibitem

\bibitem[\protect\citeauthoryear{You et~al.}{2022}]{you2022offset}
\begin{barticle}
\bauthor{\bsnm{You}, \binits{D.}},
\bauthor{\bsnm{You}, \binits{Z.}},
\bauthor{\bsnm{Zhou}, \binits{P.}},
\bauthor{\bsnm{Zhu}, \binits{J.}}:
\batitle{Theoretical analysis and experimental investigation of the
  {Floyd--Steinberg}-based fringe binary method with offset compensation for
  accurate 3d measurement}.
\bjtitle{Optics Express}
\bvolume{30}(\bissue{15}),
\bfpage{26807}--\blpage{26823}
(\byear{2022})
\doiurl{10.1364/OE.460519}
\end{barticle}
\endbibitem

\bibitem[\protect\citeauthoryear{Qiu et~al.}{2024}]{qiu2024dlp4500phaseerror}
\begin{barticle}
\bauthor{\bsnm{Qiu}, \binits{J.}},
\bauthor{\bsnm{Liu}, \binits{G.}},
\bauthor{\bsnm{Xi}, \binits{D.}},
\bauthor{\bsnm{Wu}, \binits{G.}}:
\batitle{{LUT}-based phase error compensation method for large-step
  phase-shifting algorithm in {DLP4500}-based {FPP} system}.
\bjtitle{Optics Express}
\bvolume{32}(\bissue{22}),
\bfpage{39600}--\blpage{39622}
(\byear{2024})
\doiurl{10.1364/OE.541354}
\end{barticle}
\endbibitem

\bibitem[\protect\citeauthoryear{Hu et~al.}{2023}]{hu2023discontinuities}
\begin{barticle}
\bauthor{\bsnm{Hu}, \binits{C.}},
\bauthor{\bsnm{Liu}, \binits{S.}},
\bauthor{\bsnm{Wu}, \binits{D.}},
\bauthor{\bsnm{Xu}, \binits{J.}}:
\batitle{Phase error model and compensation method for reflectivity and
  distance discontinuities in fringe projection profilometry}.
\bjtitle{Optics Express}
\bvolume{31}(\bissue{3}),
\bfpage{4405}--\blpage{4422}
(\byear{2023})
\doiurl{10.1364/OE.482158}
\end{barticle}
\endbibitem

\bibitem[\protect\citeauthoryear{Fischer et~al.}{2017}]{fischer2017evaluation}
\begin{barticle}
\bauthor{\bsnm{Fischer}, \binits{M.}},
\bauthor{\bsnm{Petz}, \binits{M.}},
\bauthor{\bsnm{Tutsch}, \binits{R.}}:
\batitle{Statistical characterization of evaluation strategies for fringe
  projection systems by means of a model-based noise prediction}.
\bjtitle{Journal of Sensors and Sensor Systems}
\bvolume{6}(\bissue{1}),
\bfpage{145}--\blpage{153}
(\byear{2017})
\doiurl{10.5194/jsss-6-145-2017}
\end{barticle}
\endbibitem

\bibitem[\protect\citeauthoryear{Zhang et~al.}{2023}]{zhang2023arrangement}
\begin{bchapter}
\bauthor{\bsnm{Zhang}, \binits{X.}},
\bauthor{\bsnm{Zhan}, \binits{J.}},
\bauthor{\bsnm{He}, \binits{L.}},
\bauthor{\bsnm{Liu}, \binits{T.}},
\bauthor{\bsnm{Xu}, \binits{S.}},
\bauthor{\bsnm{Li}, \binits{Y.}}:
\bctitle{Influence of projector pixel arrangement on 3d measurement error under
  different defocusing degree}.
In: \bbtitle{International Conference on Optical and Photonic Engineering
  (icOPEN 2022)}.
\bsertitle{Proceedings of SPIE},
vol. \bseriesno{12550},
p. \bfpage{1255022}
(\byear{2023}).
\doiurl{10.1117/12.2666809}
\end{bchapter}
\endbibitem

\bibitem[\protect\citeauthoryear{Cheng et~al.}{2024}]{cheng2024remapping}
\begin{bchapter}
\bauthor{\bsnm{Cheng}, \binits{X.}},
\bauthor{\bsnm{Shen}, \binits{M.}},
\bauthor{\bsnm{Xie}, \binits{S.}},
\bauthor{\bsnm{Li}, \binits{Y.}}:
\bctitle{Improvement of phase measurement accuracy of projector with
  diamond-shaped pixels through pixel remapping}.
In: \bbtitle{Second Advanced Imaging and Information Processing Conference
  (AIIP 2024)}.
\bsertitle{Proceedings of SPIE},
vol. \bseriesno{13282},
p. \bfpage{1328205}
(\byear{2024}).
\doiurl{10.1117/12.3040673}
\end{bchapter}
\endbibitem

\bibitem[\protect\citeauthoryear{Jia et~al.}{2026}]{jia2026dmdsimulator}
\begin{botherref}
\oauthor{\bsnm{Jia}, \binits{Z.}}, et al.:
{DMD Structured-Light Simulator}.
GitHub
(2026).
\url{https://github.com/dspangpang/dmd-structured-light-sim}
\end{botherref}
\endbibitem

\bibitem[\protect\citeauthoryear{{Texas
  Instruments}}{2015}]{ti2015lightcrafter4500}
\begin{botherref}
\oauthor{\bsnm{{Texas Instruments}}}:
DLP LightCrafter 4500 Evaluation Module User's Guide.
Texas Instruments,
(2015).
Texas Instruments
\end{botherref}
\endbibitem

\bibitem[\protect\citeauthoryear{Rousseeuw}{1984}]{rousseeuw1984leastmedian}
\begin{barticle}
\bauthor{\bsnm{Rousseeuw}, \binits{P.J.}}:
\batitle{Least median of squares regression}.
\bjtitle{Journal of the American Statistical Association}
\bvolume{79}(\bissue{388}),
\bfpage{871}--\blpage{880}
(\byear{1984})
\doiurl{10.1080/01621459.1984.10477105}
\end{barticle}
\endbibitem

\bibitem[\protect\citeauthoryear{Holland and Welsch}{1977}]{holland1977robust}
\begin{barticle}
\bauthor{\bsnm{Holland}, \binits{P.W.}},
\bauthor{\bsnm{Welsch}, \binits{R.E.}}:
\batitle{Robust regression using iteratively reweighted least-squares}.
\bjtitle{Communications in Statistics - Theory and Methods}
\bvolume{6}(\bissue{9}),
\bfpage{813}--\blpage{827}
(\byear{1977})
\doiurl{10.1080/03610927708827533}
\end{barticle}
\endbibitem

\bibitem[\protect\citeauthoryear{Iglewicz and
  Hoaglin}{1993}]{iglewicz1993outliers}
\begin{bbook}
\bauthor{\bsnm{Iglewicz}, \binits{B.}},
\bauthor{\bsnm{Hoaglin}, \binits{D.C.}}:
\bbtitle{How to Detect and Handle Outliers}.
\bpublisher{ASQC Quality Press},
\blocation{Milwaukee, WI}
(\byear{1993})
\end{bbook}
\endbibitem

\bibitem[\protect\citeauthoryear{{International Organization for
  Standardization}}{2021}]{iso10360_13_2021}
\begin{bbook}
\bauthor{\bsnm{{International Organization for Standardization}}}:
\bbtitle{Geometrical Product Specifications (GPS)---Acceptance and
  Reverification Tests for Coordinate Measuring Systems (CMS)---Part 13:
  Optical 3D CMS}.
\bpublisher{International Organization for Standardization},
\blocation{Geneva, Switzerland}
(\byear{2021}).
\bcomment{International Organization for Standardization}.
\burl{https://www.iso.org/standard/74957.html}
\end{bbook}
\endbibitem

\bibitem[\protect\citeauthoryear{Zhang
  et~al.}{2012}]{zhang2012complementarygray}
\begin{barticle}
\bauthor{\bsnm{Zhang}, \binits{Q.}},
\bauthor{\bsnm{Su}, \binits{X.}},
\bauthor{\bsnm{Xiang}, \binits{L.}},
\bauthor{\bsnm{Sun}, \binits{X.}}:
\batitle{{3-D} shape measurement based on complementary {Gray}-code light}.
\bjtitle{Optics and Lasers in Engineering}
\bvolume{50}(\bissue{4}),
\bfpage{574}--\blpage{579}
(\byear{2012})
\doiurl{10.1016/j.optlaseng.2011.06.024}
\end{barticle}
\endbibitem

\end{thebibliography}
\end{document}